\documentclass[conference]{IEEEtran}
\IEEEoverridecommandlockouts
\usepackage{booktabs}
\usepackage{tabularx}
\usepackage{cite}
\usepackage{amsmath,amssymb,amsfonts}
\usepackage{algorithmic}
\usepackage{graphicx}
\usepackage{textcomp}
\usepackage{xcolor}
\usepackage{graphicx}
\def\BibTeX{{\rm B\kern-.05em{\sc i\kern-.025em b}\kern-.08em
    T\kern-.1667em\lower.7ex\hbox{E}\kern-.125emX}}
\usepackage[ruled,vlined,linesnumbered]{algorithm2e}

\usepackage{balance}

\usepackage{graphicx}
\usepackage{float}
\allowdisplaybreaks

\begin{document}

\title{Dynamic View Selection for ISCC-enabled \\Vertical Federated Edge Learning
}
\IEEEaftertitletext{\vspace{-1 em}}
\author{\small Xiaoyan Ma$^{\star}$, Taejoon Kim$^{+}$, Christopher G. Brinton$^{\star}$\\
\small $^{\star}$Purdue University, $^{+}$Arizona State University\\
\small $^{\star}$\{ma946, cgb\}@purdue.edu, $^{+}$taejoonkim@asu.edu}
\maketitle
\vspace{-1em} 

\begin{abstract}
Vertical federated edge learning (VFEEL) enables multiple edge devices
with different feature views to collaboratively train an edge model
without sharing raw sensing data. Existing integrated sensing, communication, and
computation (ISCC)-enabled VFEEL studies
typically assume that all available views participate in every
communication round. However, full-view participation may be
learning-inefficient when some views suffer from sensing distortion,
over-the-air misalignment, or limited resources. In this paper, we examine these factors and develop a novel dynamic
view selection methodology for
AirComp-based ISCC-VFEEL. We derive a selection-aware
embedding-error decomposition and establish a convergence bound that
captures missing-view bias, sensing distortion, AirComp aggregation
error, channel noise, and batch-size-dependent variance. Guided by this
bound, we formulate a per-round joint view-selection, batch-size control,
and ISCC resource-allocation problem, and develop a greedy marginal-gain
algorithm with alternating resource allocation to select participant devices in each round. Simulations on wireless sensing tasks show that the proposed scheme consistently improves learning accuracy and sustainable
training lifetime under
different sensing impairments and resource budgets. Specifically,
it improves the test accuracy by $\sim$2x over full-view
participation and extends the feasible training lifetime in communication rounds by $\sim$94\%.
\end{abstract}

% \begin{IEEEkeywords}
% Vertical federated edge learning, integrated sensing, communication and
% computation, dynamic view selection,
% resource allocation
% \end{IEEEkeywords}
\vspace{-2mm}
\section{Introduction}
Edge perception networks enable intelligent services by sensing the
physical environment and training learning models close to data sources.
In many applications, the same target is observed by distributed devices
from complementary feature views, such as cameras, radar, LiDAR, and
wireless-channel measurements \cite{multi_view_sensing,ma2026}. Vertical
federated edge learning (VFEEL) is well suited to this setting: each
device retains its local sensing view and uploads only an encoded
embedding for collaborative model training
\cite{vfeel_isac,vfl_survey}.

The learning performance of wireless VFEEL depends jointly on sensing
quality, local computation, and embedding transmission. Integrated
sensing, communication, and computation (ISCC) provides a unified design
framework for these coupled processes \cite{simu_set1,ISCC1,ISCC0,medhi}.
Moreover, over-the-air computation (AirComp) enables low-latency embedding
aggregation by exploiting waveform superposition over wireless
multiple-access channels \cite{aircomp_feel,ma20,wireless_fading_fl}. 

Existing ISCC-enabled VFEEL designs
generally assume that all available local devices (views) participate in every round
\cite{ISCC1,ISCC0}. Full-view participation, however, is not necessarily optimal for learning in dynamic sensing environments. Although activating an additional view may provide complementary task information, its contribution can be offset by severe sensing distortion or unfavorable wireless conditions, which may introduce inaccurate embeddings, increase aggregation errors, and incur additional communication and energy costs \cite{feature_diversity}. Moreover, because different views may be correlated and contain redundant information, the marginal learning benefit of a candidate view depends on the subset of views already selected \cite{variable_complementarity,submodular_feature_selection}. View selection therefore cannot generally be performed by independently ranking individual devices. In AirComp-enabled ISCC-VFEEL, this interdependence is further complicated by the coupling between the learning utility of each selected view and the resources allocated to sensing and communication.

Dynamic view selection thus induces a fundamental tradeoff: excluding a view may introduce systematic representation bias, whereas including it may incur sensing distortion, AirComp misalignment, and additional communication and energy costs. To address this, we develop a convergence-guided framework that jointly optimizes the per-round view subset, batch size, and sensing and communication resources subject to latency and energy constraints.

\vspace{-3mm}
\subsection{Summary of Contributions}
\textbf{a) We develop a selection-aware embedding-error model and convergence bound for AirComp-enabled ISCC-VFEEL systems.} The analysis captures missing-view bias, sensing distortion, and AirComp misalignment, links view selection, batch size, and ISCC resource allocation to learning performance, and shows that larger batches cannot eliminate selection-induced bias.

\textbf{b) We establish a per-round joint optimization of view
selection, batch size, and ISCC resources under sensing,
computing, communication, latency, and energy constraints,
and develop a two-layer solution algorithm.} Specifically,
the outer layer greedily selects views according to the
marginal objective improvement, while the inner layer
optimizes the batch size, sensing and transmit powers, and
AirComp denoising factor for each candidate subset. This two-layer design preserves the coupling between view selection and resource allocation, while numerically achieving near-exhaustive solution quality with an $\sim$8.8x reduction in average per-round runtime compared with exhaustive enumeration.
%of $91.86$ms, compared with $805.64$ms for exhaustive
%enumeration.

\textbf{c) Simulations show consistent gains over full-view participation and other benchmarks under varying sensing, AirComp, and resource conditions.} The proposed scheme is observed to improve final test accuracy from 0.47 to 0.98 over full-view participation on a popular wireless sensing task. Further, it extends
the feasible training lifetime from 245 to 475 communication
rounds, thereby demonstrating the benefit of jointly adapting view selection and ISCC resource allocation.

\vspace{-3mm}
\subsection{Related Works}

\emph{1) AirComp-enabled VFEEL and vertically split learning:}
The work in \cite{vfeel_isac} established a wireless VFEEL
architecture in which devices encode different sensing views
and a coordinator fuses their embeddings for training.
Building on this architecture, \cite{cloud_ran} jointly
optimized AirComp transceivers and fronthaul quantization
for efficient embedding delivery. Communication-efficient VFEEL
was further investigated in \cite{infocom_tvfl}, which enables
tunable model serving under heterogeneous communication
conditions.
Nevertheless, these studies assume a predetermined
participant set, rather than dynamically selecting sensing views
according to time-varying sensing, computing, and communication resource
conditions.
\begin{figure}[t]
    \centering
\includegraphics[width=0.85\linewidth]{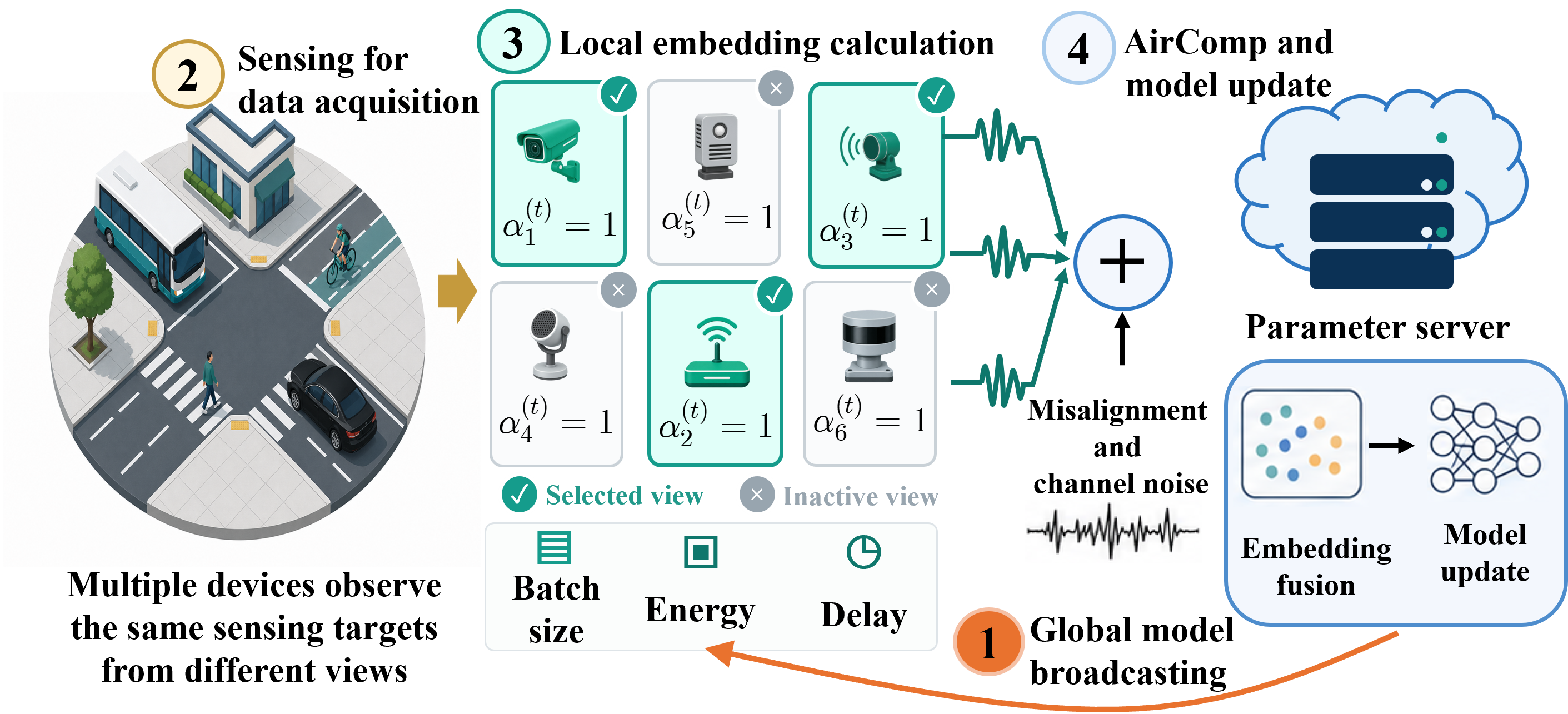}
    \caption{System model of the considered ISCC-enabled VFEEL system.}
    \label{fig:systemmodel}
\end{figure}

\emph{2) AirComp-enabled horizontal FEEL and device selection:}
Wireless FEEL has been extensively studied from the
perspectives of resource optimization, device participation,
and model aggregation. The work in
\cite{infocom_wireless_fl} jointly characterized the
learning-time, communication, computation, and energy
tradeoffs over wireless networks. Device sampling under
heterogeneous communication, computation, and data
conditions was investigated in \cite{infocom_device_sampling}.
For AirComp-enabled FEEL, \cite{infocom_ota_learning}
jointly optimized online model training and analog aggregation
under time-varying channels and long-term transmit-power
constraints. Energy-aware client selection and receive
beamforming were considered in \cite{energy_aware_aircomp}. These studies primarily consider horizontal
federated learning, where devices upload model updates
computed from sample-partitioned datasets. In VFEEL,
excluding a device removes an entire
feature component and may introduce subset-dependent
missing-view bias, which is not captured by conventional
device selection or AirComp-FEEL resource allocation criteria.

\emph{3) AirComp-enabled ISCC-VFEEL:}
The work in \cite{simu_set1} linked sensing quality and resource
allocation to federated learning performance. Subsequently,
\cite{ISCC1} used convergence analysis to jointly optimize the sensing
batch size, sensing and transmit powers, and the AirComp denoising factor,
while \cite{model_dropout} incorporated controllable model dropout to
reduce computation and communication costs. The ISCC framework was
extended to AirComp-based VFEEL in \cite{ISCC0}; however, full-view
participation was retained. For edge inference, \cite{iscc_inference}
jointly optimized sensing, communication, and computation resources, while
energy-aware ISCC inference was investigated in
\cite{energy_iscc_inference}. Device scheduling for ISCC-based multiview
inference was considered in \cite{iscc_multiview}, where the scheduling
criterion targets a fixed pretrained model. Therefore, these works do not
jointly capture selection-induced missing-view effects, iterative model evolution, batch-size-dependent gradient
variance, and ISCC resource optimization during VFEEL
training.
\vspace{-3mm}
\enlargethispage{1.2\baselineskip}
\section{System Model}
We consider an ISCC-enabled VFEEL system consisting of one parameter server (PS) and $K$ sensing
devices as shown in Fig. \ref{fig:systemmodel}. The devices observe the same learning targets from
different feature views. Each device (view) processes its locally sensed data using
a local encoder and transmits the resulting embedding to the PS via AirComp \cite{cloud_ran}.

\subsection{AirComp-enabled ISCC-VFEEL}
Each communication round consists of four main steps as shown in Fig. \ref{fig:systemmodel}. First, the PS
determines the participating view set and the associated sensing,
computation, and communication configurations according to the
available learning, channel, and resource states. Second, each
selected device collects a batch of sensing samples and processes
them using its local encoder to generate view-specific embeddings,
while the unselected devices remain idle. Third, the selected
devices simultaneously transmit their analog embeddings through AirComp,
and the PS recovers the fused embedding using a
server-side denoising factor. Finally, the server-side model
computes the training loss using the fused embedding and the
corresponding labels, updates its model parameters, and feeds back
the required gradient for updating the local
encoders.
Since sensing quality, AirComp wireless channels, and residual resources of devices vary over time, the participating view set and
the corresponding ISCC resource allocation must be jointly adapted
in each communication round.

\vspace{-2mm}
\subsection{Dynamic View Selection}
In the $t$-th communication round, we define the binary
view-selection variable as
\begingroup
\setlength{\abovedisplayskip}{2pt}
\setlength{\abovedisplayshortskip}{2pt}
\setlength{\belowdisplayskip}{1pt}
\setlength{\belowdisplayshortskip}{1pt}
\begin{equation}
\alpha_k^{(t)}
=
\begin{cases}
1, & \text{if view $k$ participates in round $t$},\\
0, & \text{otherwise},
\end{cases}
\label{eq:selection_variable}
\end{equation}
\endgroup
where $k\in\mathcal{K}\triangleq\{1,\ldots,K\}$, and $
\sum_{k=1}^{K}\alpha_k^{(t)} \geq 1$.
 Accordingly, the
set of selected views in round $t$ is
$
\mathcal{S}^{(t)}
=
\left\{k\in\mathcal{K}:\alpha_k^{(t)}=1\right\}$. In existing ISCC-enabled VFEEL schemes where all
available views participate in every communication round, only the corresponding sensing and communication
resources are optimized \cite{ISCC0,ISCC1}. \textit{In contrast, we dynamically determine $\mathcal{S}^{(t)}$ according to the time-varying learning, sensing, and communication states.} Activating an additional view can improve the task representation available at the PS. However, it also introduces sensing
distortion, AirComp aggregation error, and resource consumption. Our objective is to select an informative and reliable subset of views in each round to improve learning convergence under sensing, computing, communication, latency, and energy constraints.

\subsection{Ideal Fused Embeddings}

For training sample $i$ in communication round $t$, let
\begingroup
\setlength{\abovedisplayskip}{2pt}
\setlength{\abovedisplayshortskip}{2pt}
\setlength{\belowdisplayskip}{1pt}
\setlength{\belowdisplayshortskip}{1pt}
\begin{equation}
\psi_{k,i}^{(t)}
=
\psi_k\left(
\theta_k^{(t)};\xi_{k,i}^{(t)}
\right)
\end{equation}
\endgroup
denote the ideal embedding generated from the noise-free sensing
data $\xi_{k,i}^{(t)}$ of device $k$, where $\psi_k(\cdot)$ is the local encoder and ${\theta}_k^{(t)}$ denotes its model parameters in round $t$. Although the sensing views and encoder parameters are view-specific, all local encoders output embeddings in a common $d_z$-dimensional space to
enable element-wise sum fusion through AirComp \cite{ISCC1}. The ideal full-view
embedding is
$
\psi_i^{(t)}
=
\sum_{k=1}^{K}\psi_{k,i}^{(t)}$.
Let $\widetilde{\xi}_{k,i}^{(t)}$ denote the noisy sensing
observation and define the effective AirComp coefficient as
$
\beta_k^{(t)}
=h_k^{(t)}\sqrt{p_k^{(t)}}/
{\sqrt{\eta^{(t)}}}$,
where $h_k^{(t)}$, $p_k^{(t)}$, and $\eta^{(t)}$ respectively
denote the uploading channel coefficient, transmission power, and
server-side denoising factor. The actual fused embedding with errors received by the PS is
\begingroup
\setlength{\abovedisplayskip}{2pt}
\setlength{\abovedisplayshortskip}{2pt}
\setlength{\belowdisplayskip}{1pt}
\setlength{\belowdisplayshortskip}{1pt}
\begin{equation}
\widetilde{\psi}_i^{(t)}
=
\sum_{k=1}^{K}
\alpha_k^{(t)}\beta_k^{(t)}
\psi_k\left(
\theta_k^{(t)};
\widetilde{\xi}_{k,i}^{(t)}
\right)
+
\frac{z_i^{(t)}}{\sqrt{\eta^{(t)}}},
\label{eq:received_embedding}
\end{equation}
\endgroup
where $z_i^{(t)}$ denotes the additive channel noise.
\vspace{-2mm}
\subsection{Embedding Error Decomposition}

Define the sensing-induced embedding perturbation of device $k$ as
\begingroup
\setlength{\abovedisplayskip}{2pt}
\setlength{\abovedisplayshortskip}{2pt}
\setlength{\belowdisplayskip}{1pt}
\setlength{\belowdisplayshortskip}{1pt}
\begin{equation}
d_{k,i}^{(t)}
=
\psi_k\left(
\theta_k^{(t)};
\widetilde{\xi}_{k,i}^{(t)}
\right)
-
\psi_{k,i}^{(t)}.
\label{eq:sensing_perturbation}
\end{equation}
\endgroup
The total fused-embedding error is
\begingroup
\setlength{\abovedisplayskip}{2pt}
\setlength{\abovedisplayshortskip}{2pt}
\setlength{\belowdisplayskip}{1pt}
\setlength{\belowdisplayshortskip}{1pt}
\begin{equation}
\epsilon_i^{(t)}
=
\widetilde{\psi}_i^{(t)}
-
\psi_i^{(t)}.
\label{eq:total_embedding_error}
\end{equation}
\endgroup
Substituting
\eqref{eq:received_embedding} into \eqref{eq:total_embedding_error}
yields
\begingroup
\setlength{\abovedisplayskip}{2pt}
\setlength{\abovedisplayshortskip}{2pt}
\setlength{\belowdisplayskip}{1pt}
\setlength{\belowdisplayshortskip}{1pt}
\begin{equation}
{\footnotesize
\begin{aligned}
\epsilon_i^{(t)}
\!\!=\!\!\!\!
\sum_{k=1}^{K}\!\!
\alpha_k^{(t)}\!
\left(\!\beta_k^{(t)}\!\!-\!\!1\!\right)\!
\psi_{k,i}^{(t)}
\!\!+\!\!\!\sum_{k=1}^{K}\!
\alpha_k^{(t)}\beta_k^{(t)}\!
d_{k,i}^{(t)}
\!-\!\!\!
\sum_{k=1}^{K}\!\!
\left(1\!\!-\!\alpha_k^{(t)}\!\right)\!
\psi_{k,i}^{(t)}
\!+\!\!
\frac{z_i^{(t)}}{\sqrt{\eta^{(t)}}}.
\end{aligned}}
\label{eq:error_decomposition}
\end{equation}
\endgroup
The four terms in \eqref{eq:error_decomposition} represent AirComp alignment error, sensing-induced embedding
error, missing-view error, and channel-noise error, respectively. Unlike sensing perturbations and channel noise, the missing-view term
is generally not zero-mean because view selection removes an entire
feature block from the full-view representation \cite{miss_modality_survey,miss_nonzero}.
Let
\begingroup
\setlength{\abovedisplayskip}{2pt}
\setlength{\abovedisplayshortskip}{2pt}
\setlength{\belowdisplayskip}{1pt}
\setlength{\belowdisplayshortskip}{1pt}
\begin{equation}
  \mu_k^{(t)}
=
\mathbb{E}\left[
\psi_{k,i}^{(t)}
\mid\mathcal{F}_t
\right]  
\end{equation}
\endgroup
denote the conditional mean embedding contribution of view $k$, and $\mathcal{F}_t$ contains the model parameters and historical
decisions before round $t$, together with the current channel estimates,
reported sensing-quality indicators, and residual-resource states
available before view selection. Under the zero-mean sensing perturbation and additive white Gaussian noise (AWGN) channel model \cite{ISCC0, ISCC1}, i.e.,
$\mathbb{E}[{d}_{k,i}^{(t)}|\mathcal{F}_t]=0$ and
$\mathbb{E}[{z}_i^{(t)}|\mathcal{F}_t]=0$, the conditional
embedding bias is
\begingroup
\setlength{\abovedisplayskip}{2pt}
\setlength{\abovedisplayshortskip}{2pt}
\setlength{\belowdisplayskip}{1pt}
\setlength{\belowdisplayshortskip}{1pt}
\begin{equation}
\resizebox{0.8\linewidth}{!}{$
b_{\psi}^{(t)}
=
\mathbb{E}\left[
\epsilon_i^{(t)}
\mid\mathcal{F}_t
\right]
=
\sum_{k=1}^{K}
\left(
\alpha_k^{(t)}\beta_k^{(t)}-1
\right)
\mu_k^{(t)}.$}
\label{eq:embedding_bias}
\end{equation}
\endgroup
When the selected devices are approximately aligned, i.e.,
$\beta_k^{(t)}\approx1$, \eqref{eq:embedding_bias} reduces to
$
b_{\psi}^{(t)}
\approx
-
\sum_{k:\alpha_k^{(t)}=0}\mu_k^{(t)}$. Thus, omitting views affects the fused embedding in two ways. First, it introduces a systematic shift in the conditional embedding mean, quantified by $b_{\psi}^{(t)}$. Second, it induces sample-dependent deviations around this mean, which are characterized later by
$V_{\psi}^{(t)}$ in \eqref{eq:gradient_variance_stability}. The former represents the persistent mean displacement of the fused embedding, rather than a
complete measure of the semantic informativeness of a view.
% \enlargethispage{1.5\baselineskip}
\vspace{-1.7mm}
\section{Selection-Aware Convergence Analysis}
\label{sec:analysis}
In this section, we characterize how dynamic view selection, sensing distortion, and AirComp aggregation jointly affect the convergence behavior of ISCC-enabled VFEEL. Let
$
\boldsymbol{w}^{(t)}
=
\left[
{\theta}_0^{(t)};{\theta}_1^{(t)};\cdots;{\theta}_K^{(t)}
\right]
$
collect the trainable parameters of the server-side model and all local encoders at communication round $t$, where ${\theta}_0^{(t)}$ contains the parameters of the central model at the PS and ${\theta}_k^{(t)}$ contains the parameters of the local encoder at device $k$. 
Since only the selected devices update their local encoders, define the
block-diagonal selection matrix
\begin{equation}
\boldsymbol{M}^{(t)}
=
\operatorname{blkdiag}
\left(
\boldsymbol{I}_{d_0},
\alpha_1^{(t)}\boldsymbol{I}_{d_1},
\ldots,
\alpha_K^{(t)}\boldsymbol{I}_{d_K}
\right),
\label{eq:gradient_selection_matrix}
\end{equation}
where $d_k$ is the dimension of ${\theta}_k$. The server-side
parameter block is always active, whereas the $k$-th local encoder is
updated only when $\alpha_k^{(t)}=1$. The ideal full-view learning objective is defined as
\begingroup
\setlength{\abovedisplayskip}{2pt}
\setlength{\abovedisplayshortskip}{2pt}
\setlength{\belowdisplayskip}{1pt}
\setlength{\belowdisplayshortskip}{1pt}
\begin{equation}
\resizebox{0.85\linewidth}{!}{$
F(\boldsymbol{w})
=
\mathbb{E}_{(\boldsymbol{X},Y)}
\left[
f\left(
\theta_0,
\sum_{k=1}^{K}
\psi_k(X_k;\theta_k);
Y
\right)
\right].$}
\label{eq:global_objective}
\end{equation}
\endgroup
where $X_k$ denotes the sensing view observed by device $k$, $Y$ denotes the label, and $f(\cdot)$ denotes the loss function evaluated at the edge server. This objective represents the ideal full-view learning problem, where the prediction is made using the fused embedding generated from all sensing views without view selection, sensing distortion, or AirComp aggregation error. Therefore, $F(\boldsymbol{w})$ serves as the benchmark objective with respect to which the impact of dynamic view selection and wireless impairments will be analyzed.

Let $\mathbf{g}^{(t)}$ denote the ideal full-view mini-batch
stochastic gradient. Since only the active parameter blocks are updated,
the effective stochastic gradient used by the system is
\begingroup
\setlength{\abovedisplayskip}{2pt}
\setlength{\abovedisplayshortskip}{2pt}
\setlength{\belowdisplayskip}{1pt}
\setlength{\belowdisplayshortskip}{1pt}
\begin{equation}
\widetilde{\mathbf{g}}^{(t)}
=
\boldsymbol{M}^{(t)}
\mathbf{g}^{(t)}
+
\boldsymbol{e}_g^{(t)},
\label{eq:masked_actual_gradient}
\end{equation}
\endgroup
where $\boldsymbol{e}_g^{(t)}$ denotes the gradient perturbation over
the active parameter blocks caused by view selection, sensing distortion,
AirComp misalignment, and channel noise, zero-masked on inactive encoder blocks,
i.e.,
$
\bigl(\boldsymbol I-\boldsymbol M^{(t)}\bigr)
\boldsymbol e_g^{(t)}=\boldsymbol 0.
$
Hence, unselected local encoders receive neither ideal-gradient
updates nor perturbation-induced updates. The model is updated as
\begingroup
\setlength{\abovedisplayskip}{1pt}
\setlength{\abovedisplayshortskip}{1pt}
\setlength{\belowdisplayskip}{1pt}
\setlength{\belowdisplayshortskip}{1pt}
\begin{equation} \label{eq:model_update}
\mathbf{w}^{(t+1)}
=
\mathbf{w}^{(t)}
-
\gamma
\tilde{\mathbf{g}}^{(t)},
\end{equation}
\endgroup
where $\gamma>0$ is the learning rate. Hence, the convergence behavior depends on how large the gradient perturbation $\mathbf{e}_g^{(t)}$ is, and how it is related to the embedding error caused by dynamic view selection and ISCC transmission \cite{airfedavg_power}.

\subsection{Analysis Assumptions}

We introduce the following standard assumptions to facilitate convergence analysis \cite{ISCC0,ISCC1}.

\textbf{Assumption 1 (Smoothness and lower boundedness).}
The global objective $F(\boldsymbol{w})$ is $L$-smooth, i.e.,
\begingroup
\setlength{\abovedisplayskip}{2pt}
\setlength{\abovedisplayshortskip}{2pt}
\setlength{\belowdisplayskip}{1pt}
\setlength{\belowdisplayshortskip}{1pt}
\begin{equation}
F(\boldsymbol{u})
\leq
F(\boldsymbol{v})
+
\left\langle
\nabla F(\boldsymbol{v}),
\boldsymbol{u}-\boldsymbol{v}
\right\rangle
+
\frac{L}{2}
\left\|
\boldsymbol{u}-\boldsymbol{v}
\right\|^2,
\end{equation}
\endgroup
for any $\boldsymbol{u}$ and $\boldsymbol{v}$. Moreover, $F(\boldsymbol{w})$ is lower bounded by $F^*$.

\textbf{Assumption 2 (Unbiased per-sample stochastic gradient).}
Let $\mathbf{g}_i^{(t)}$ denote the ideal stochastic gradient
computed from the $i$-th clean full-view training sample in round
$t$. Conditioned on $\mathcal{F}_t$, $\mathbf{g}_i^{(t)}$ is an
unbiased estimator of the full gradient and has bounded per-sample
variance, i.e.,
$
\mathbb{E}
\left[
\mathbf{g}_i^{(t)}
\mid
\mathcal{F}_t
\right]
=
\nabla F(\boldsymbol{w}^{(t)}),
$
and
$
\mathbb{E}
\left[
\left\|
\mathbf{g}_i^{(t)}
-
\nabla F(\boldsymbol{w}^{(t)})
\right\|^2
\mid
\mathcal{F}_t
\right]
\leq
\sigma_g^2,
\quad
i=1,\ldots,b^{(t)}$.
The ideal mini-batch stochastic gradient is defined as
$
\mathbf{g}^{(t)}
=
\frac{1}{b^{(t)}}
\sum_{i=1}^{b^{(t)}}
\mathbf{g}_i^{(t)}.
$
If the per-sample stochastic-gradient noises are conditionally
uncorrelated, then
$
\mathbb{E}
\left[
\mathbf{g}^{(t)}
\mid
\mathcal{F}_t
\right]
=
\nabla F(\boldsymbol{w}^{(t)})$,
and
$
\mathbb{E}
\left[
\left\|
\mathbf{g}^{(t)}
-
\nabla F(\boldsymbol{w}^{(t)})
\right\|^2
\mid
\mathcal{F}_t
\right]
\leq
\sigma_g^2/b^{(t)}.$

\textbf{Assumption 3 (Embedding-to-gradient moment stability).}
Let
$
\boldsymbol{b}_g^{(t)}
=
\mathbb{E}
\left[
\boldsymbol{e}_g^{(t)}
\mid
\mathcal{F}_t
\right]$
denote the conditional gradient bias induced by the erroneous fused
embedding, and define the corresponding centered gradient perturbation as
$
\boldsymbol{\xi}^{(t)}
=
\boldsymbol{e}_g^{(t)}
-
\boldsymbol{b}_g^{(t)}$.
By construction, we have 
$
\mathbb{E}
\left[
\boldsymbol{\xi}^{(t)}
\mid
\mathcal{F}_t
\right]
={0}$.
There exist constants $\rho>0$ and $\bar{\chi}\geq 0$ such that the conditional gradient
bias satisfies
$
\left\|
\boldsymbol{b}_g^{(t)}
\right\|^2
\leq
\rho^2
\left\|
\boldsymbol{b}_{\psi}^{(t)}
\right\|^2+
\bar{\chi}^2$,
and the centered mini-batch gradient perturbation satisfies
\begingroup
\setlength{\abovedisplayskip}{2pt}
\setlength{\abovedisplayshortskip}{2pt}
\setlength{\belowdisplayskip}{1pt}
\setlength{\belowdisplayshortskip}{1pt}
\begin{equation} \label{eq:gradient_variance_stability}
 \mathbb{E}
\left[
\left\|
\boldsymbol{\xi}^{(t)}
\right\|^2
\mid
\mathcal{F}_t
\right]
\leq
\frac{
\rho^2 V_{\psi}^{(t)}
}{
b^{(t)}
}.   
\end{equation}
\endgroup
Here, $\bar{\chi}$ uniformly bounds the nonlinear mean shift
from the centered embedding error over the feasible region and $V_{\psi}^{(t)}$ denotes the conditional second moment
of the centered per-sample embedding error. Define the masked ideal mini-batch stochastic-gradient noise as
$
\boldsymbol{\zeta}^{(t)}
=
\boldsymbol{M}^{(t)}
\left(
\boldsymbol{g}^{(t)}
-
\nabla F\left(\boldsymbol{w}^{(t)}\right)
\right)$.
We assume that the ideal stochastic-gradient noise and the centered
embedding-induced gradient perturbation are conditionally orthogonal,
i.e.,
$
\mathbb{E}
\left[
\left\langle
\boldsymbol{\zeta}^{(t)},
\boldsymbol{\xi}^{(t)}
\right\rangle
\mid
\mathcal{F}_t
\right]
=
0$. Assumption 3 separates the embedding-induced gradient perturbation into a conditional gradient-bias component
$\boldsymbol{b}_g^{(t)}$ and a centered sample-dependent
component $\boldsymbol{\xi}^{(t)}$. The former is bounded
in terms of %the conditional embedding-mean displacement
${b}_{\psi}^{(t)}$ defined in \eqref{eq:embedding_bias}, while
$V_{\psi}^{(t)}$ characterizes the effect of centered
embedding fluctuations.
%The constant $\bar{\chi}$ accounts for uniformly bounded higher-order mean shifts introduced by the nonlinear embedding-to-gradient mapping.

\subsection{Error Component Bounds}

\subsubsection{View-induced error}
To characterize the random component of the embedding error, we first define the centered embedding as
\begingroup
\setlength{\abovedisplayskip}{2pt}
\setlength{\abovedisplayshortskip}{2pt}
\setlength{\belowdisplayskip}{1pt}
\setlength{\belowdisplayshortskip}{1pt}
\begin{equation}
\bar{{\psi}}_{k,i}^{(t)}
=
{\psi}_{k,i}^{(t)}
-
{\mu}_k^{(t)}.
\end{equation}
\endgroup
By construction, we have
$\mathbb{E}
\left[
\bar{{\psi}}_{k,i}^{(t)}
\mid
\mathcal{F}_t
\right]
={0}$.
Thus, ${\mu}_k^{(t)}$ captures the average embedding contribution of view $k$, while $\bar{{\psi}}_{k,i}^{(t)}$ captures the sample-dependent fluctuation around this average contribution. Using the decomposition
$\psi_{k,i}^{(t)}=\mu_k^{(t)}+\bar{\psi}_{k,i}^{(t)}$,
the selection- and AirComp-induced embedding error can be written as the
sum of two parts. The first part,
$\sum_{k=1}^{K}(\alpha_k^{(t)}\beta_k^{(t)}-1)\mu_k^{(t)}$,
corresponds to the conditional bias in \eqref{eq:embedding_bias}, while the second part,
$\sum_{k=1}^{K}(\alpha_k^{(t)}\beta_k^{(t)}-1)
\bar{\psi}_{k,i}^{(t)}$, is zero-mean conditioned on
$\mathcal{F}_t$. Therefore, we quantify this random component by its
conditional mean-square fluctuation:
\begingroup
\setlength{\abovedisplayskip}{2pt}
\setlength{\abovedisplayshortskip}{2pt}
\setlength{\belowdisplayskip}{1pt}
\setlength{\belowdisplayshortskip}{1pt}
\begin{equation} \label{C_view}
{\footnotesize
C_{\mathrm{view}}^{(t)}
=
\mathbb{E}
\left[
\left\|
\sum_{k=1}^{K}
\left(
\alpha_k^{(t)}
\beta_k^{(t)}
-
1
\right)
\bar{{\psi}}_{k,i}^{(t)}
\right\|^2
\mid
\mathcal{F}_t
\right].}
\end{equation}
\endgroup
This term accounts for the random fluctuation caused by both selected and unselected views. For a selected view, $\alpha_k^{(t)}=1$, and the coefficient becomes $\beta_k^{(t)}-1$, which corresponds to the residual AirComp alignment error acting on the centered embedding. For an unselected view, $\alpha_k^{(t)}=0$, and the coefficient becomes $-1$, which corresponds to the random variation of the missing view around its mean contribution.

Under conditionally uncorrelated view embeddings \cite{ISCC0,ISCC1}, the cross terms among different views vanish. Specifically, for $k\neq \ell$, we have
$\mathbb{E}
\left[
\left\langle
\bar{{\psi}}_{k,i}^{(t)},
\bar{{\psi}}_{\ell,i}^{(t)}
\right\rangle
\mid
\mathcal{F}_t
\right]
=
0.$
Then, the fluctuation term in \eqref{C_view} can be upper bounded as
\begingroup
\setlength{\abovedisplayskip}{2pt}
\setlength{\abovedisplayshortskip}{2pt}
\setlength{\belowdisplayskip}{1pt}
\setlength{\belowdisplayshortskip}{1pt}
\begin{equation} \label{view_upper}
C_{\mathrm{view}}^{(t)}
\leq
\sum_{k=1}^{K}
\left(
\alpha_k^{(t)}
\beta_k^{(t)}
-
1
\right)^2
\nu_k^2,
\end{equation}
\endgroup
where
$
\nu_k^2
\triangleq
\mathbb{E}
\left[
\left\|
\bar{{\psi}}_{k,i}^{(t)}
\right\|^2
\mid
\mathcal{F}_t
\right]$
denotes the conditional variance of view $k$'s centered embedding, measuring the sample-dependent variation after removing $k$'s mean contribution.

\subsubsection{Sensing-induced error}
We next bound the sensing-induced embedding error. Recall that
$
{d}_{k,i}^{(t)}
=
{\psi}_k
\left(
{\theta}_k^{(t)};
\tilde{\xi}_{k,i}^{(t)}
\right)
-
{\psi}_{k,i}^{(t)}
$
denotes the embedding perturbation caused by noisy sensing observation as we defined in \eqref{eq:sensing_perturbation}. If the local encoder is $G_2$-Lipschitz with respect to the sensing input \cite{ISCC1}, then the sensing perturbation in the raw observation is propagated to the embedding space with an amplification factor at most $G_2$ \cite{robust_large_margin_dnn,parseval_networks}.
%After AirComp, this perturbation is further scaled by the effective coefficient $\beta_k^{(t)}$. 
For a selected device, the sensing-induced error is bounded by \cite{ISCC1}
\begingroup
\setlength{\abovedisplayskip}{2pt}
\setlength{\abovedisplayshortskip}{2pt}
\setlength{\belowdisplayskip}{1pt}
\setlength{\belowdisplayshortskip}{1pt}
\begin{equation} \label{sense_error}
{\footnotesize
C_{k,\mathrm{sense}}^{(t)}
=
\frac{
\left(
h_k^{(t)}
\right)^2
p_k^{(t)}
}{
\eta^{(t)}
}
G_2^2
\left(
\delta_{k,s,(t)}^2
+
\frac{
\delta_s^2
}{
p_{k,s}^{(t)}
}
\right),}
\end{equation}
\endgroup
where $\delta_{k,s,(t)}^2$ denotes the intrinsic sensing distortion floor of device $k$ in round $t$ \cite{ISCC1}, while $\delta_s^2/p_{k,s}^{(t)}$ captures the power-dependent sensing noise, and
$
\left(
h_k^{(t)}
\right)^2
p_k^{(t)}/
\eta^{(t)}
=
\left(
\beta_k^{(t)}
\right)^2$
is the squared AirComp scaling factor. \eqref{sense_error} shows that increasing sensing power reduces the power-dependent sensing distortion, while poor AirComp scaling may amplify the sensing-induced embedding error at the server.

\subsubsection{AirComp alignment error}
The AirComp alignment error of a selected device is caused by the mismatch of AirComp coefficient $\beta_k^{(t)}$. If the embedding norm of device $k$ is bounded by $B_k$ \cite{easter,iot}, i.e.,
$\left\|
\boldsymbol{\psi}_{k,i}^{(t)}
\right\|
\leq
B_k$,
then the AirComp alignment error is bounded by
\begingroup
\setlength{\abovedisplayskip}{2pt}
\setlength{\abovedisplayshortskip}{2pt}
\setlength{\belowdisplayskip}{1pt}
\setlength{\belowdisplayshortskip}{1pt}
\begin{equation}
\resizebox{0.5\linewidth}{!}{$
C_{k,\mathrm{air}}^{(t)}
=
\left(
\frac{
h_k^{(t)}
\sqrt{p_k^{(t)}}
}{
\sqrt{\eta^{(t)}}
}
-
1
\right)^2
B_k^2.$}
\end{equation}
\endgroup
Equivalently, $C_{k,\mathrm{air}}^{(t)}=(\beta_k^{(t)}-1)^2B_k^2$. Hence, the AirComp alignment error vanishes when $\beta_k^{(t)}=1$, and increases as the effective AirComp coefficient deviates from the desired value.

Conditioned on $\mathcal{F}_t$, we assume that the centered clean-view
fluctuations, sensing perturbations across devices, and channel noise
are mutually uncorrelated \cite{ISCC0,ISCC1}.
Combining the view-dependent fluctuation, the sensing-induced embedding error, and the channel noise, the conditional variance of the fused-embedding error can be upper bounded by
\begingroup
\setlength{\abovedisplayskip}{2pt}
\setlength{\abovedisplayshortskip}{2pt}
\setlength{\belowdisplayskip}{1pt}
\setlength{\belowdisplayshortskip}{1pt}
\begin{equation}
V_{\psi}^{(t)}
\leq
C_{\mathrm{view}}^{(t)}
+
\sum_{k=1}^{K}
\alpha_k^{(t)}
C_{k,\mathrm{sense}}^{(t)}
+
\frac{\sigma_z^2}{\eta^{(t)}}.
\label{eq:embedding_variance_bound0}
\end{equation}
\endgroup
The first term $C_{\mathrm{view}}^{(t)}$ captures the fluctuation caused by missing views and residual AirComp alignment errors as in \eqref{C_view}. The second term in \eqref{eq:embedding_variance_bound0} captures the sensing-induced embedding errors of selected views only, since unselected views do not upload sensing-generated embeddings. The last term is the AirComp channel noise after server-side denoising.

%It is useful to obtain a separable upper bound with respect to the selection variables.
From \eqref{view_upper}, when view $k$ is selected, i.e., $\alpha_k^{(t)}=1$,
\begingroup
\setlength{\abovedisplayskip}{2pt}
\setlength{\abovedisplayshortskip}{2pt}
\setlength{\belowdisplayskip}{1pt}
\setlength{\belowdisplayshortskip}{1pt}
\begin{equation}
    \left(
\alpha_k^{(t)}
\beta_k^{(t)}
-
1
\right)^2
\nu_k^2
=
\left(
\beta_k^{(t)}
-
1
\right)^2
\nu_k^2
\leq
C_{k,\mathrm{air}}^{(t)},
\end{equation}
\endgroup
where the last inequality follows from $\nu_k^2\leq B_k^2$.
The substitution $\nu_k^2\leq B_k^2$ constitutes a
conservative deterministic relaxation that converts the
selected-view fluctuation into the explicit AirComp-error
surrogate $C_{k,\mathrm{air}}^{(t)}$, thereby facilitating a
computationally tractable resource-allocation formulation.
When view $k$ is not selected, i.e., $\alpha_k^{(t)}=0$, we have
$
\left(
\alpha_k^{(t)}
\beta_k^{(t)}
-
1
\right)^2
\nu_k^2
=
\nu_k^2$.
Therefore,
$
C_{\mathrm{view}}^{(t)}
\leq
\sum_{k=1}^{K}
\alpha_k^{(t)}
C_{k,\mathrm{air}}^{(t)}
+
\sum_{k=1}^{K}
\left(
1-\alpha_k^{(t)}
\right)
\nu_k^2.$
Substituting this bound into \eqref{eq:embedding_variance_bound0} yields the separable upper bound
\begingroup
\setlength{\abovedisplayskip}{2pt}
\setlength{\abovedisplayshortskip}{2pt}
\setlength{\belowdisplayskip}{1pt}
\setlength{\belowdisplayshortskip}{1pt}
\begin{equation}\label{eq:separable_variance_bound}
V_{\psi}^{(t)}
\!\!\leq\!\!
\sum_{k=1}^{K}\!\!
\alpha_k^{(t)}\!\!
\left(\!
C_{k,\mathrm{air}}^{(t)}
\!\!+\!\!
C_{k,\mathrm{sense}}^{(t)}
\right)
\!\!+\!\!\!
\sum_{k=1}^{K}\!\!
\left(
1\!-\!\alpha_k^{(t)}
\right)
\nu_k^2
\!\!+\!\!
\frac{\sigma_z^2}{\eta^{(t)}}.
\end{equation} 
\endgroup
The first sum in \eqref{eq:separable_variance_bound} is the participation cost of selected views, including both AirComp alignment and sensing-induced embedding errors. The second sum is the missing-view variance caused by unselected views. Therefore, selecting a view reduces the missing-view variance but may introduce sensing and AirComp errors, while dropping a view avoids its sensing and communication errors but creates missing-view bias and variance. For an omitted view, the error bound contains both
first-moment displacement and centered fluctuation. Thus,
even if ${\mu}_k^{(t)}\approx{0}$,
its omission is still penalized through $\nu_k^2$. %in \eqref{eq:separable_variance_bound}.
%;${\mu}_k^{(t)}$ is not used as a standalone semantic-informativeness score.

\vspace{-1mm}
\subsection{Convergence Analysis}
\vspace{-1mm}
We now establish the convergence performance of the considered
selection-aware VFEEL system.

\textbf{Theorem 1 (Selection-aware convergence of the server model and active encoder blocks):} Under Assumptions 1-3, let the learning rate be constant
and satisfy $0<\gamma\leq\frac{1}{4L}$.
After $T$ communication rounds, we have
\begingroup
\setlength{\abovedisplayskip}{2pt}
\setlength{\abovedisplayshortskip}{2pt}
\setlength{\belowdisplayskip}{1pt}
\setlength{\belowdisplayshortskip}{1pt}
\begin{equation} \label{eq:main_convergence_bound_batch}
\resizebox{0.89\linewidth}{!}{$
\begin{aligned}
&\frac{1}{T}\sum_{t=0}^{T-1}
\mathbb{E}\!\left[
\left\|
\nabla_{{\theta}_0}
F(\boldsymbol{w}^{(t)})
\right\|^2
\right] \le
\frac{1}{T}\sum_{t=0}^{T-1}
\mathbb{E}\!\left[
\left\|
\boldsymbol{M}^{(t)}
\nabla F(\boldsymbol{w}^{(t)})
\right\|^2
\right]\\
&\le
\frac{2\left(F(\boldsymbol{w}^{(0)})-F^\star\right)}
{\gamma T}
+\frac{L\gamma}{T}
\sum_{t=0}^{T-1}
\mathbb{E}\!\left[
\frac{\sigma_g^2}{b^{(t)}}
\right]\\
&\quad+\!\!
\frac{5\rho^2}{2T}
\!\!\sum_{t=0}^{T-1}
\mathbb{E}\left[
\left\|
\boldsymbol b_\psi^{(t)}
\right\|^2
\right]
\!\!+\!\!\frac{5\bar{\chi}^2}{2}
\!\!+\!\!\frac{L\gamma\rho^2}{T}
\sum_{t=0}^{T-1}
\mathbb{E}\!\left[
\frac{V_\psi^{(t)}}{b^{(t)}}
\right]\!.
\end{aligned}$}
\end{equation}
\endgroup

% \begin{equation}
% \resizebox{0.95\linewidth}{!}{$
% \begin{aligned}
% &\frac{1}{T}
% \sum_{t=0}^{T-1}
% \mathbb{E}
% \left[
% \left\|
% \boldsymbol{M}^{(t)}
% \nabla F(\boldsymbol{w}^{(t)})
% \right\|^2
% \right]
% \leq{}
% \frac{
% 2\left(F(\boldsymbol{w}^{(0)})-F^\star\right)
% }{
% \gamma T
% }
% \\&\!\!\!+\!
% \frac{L\gamma}{T}
% \!\!\sum_{t=0}^{T-1}\!
% \mathbb{E}\!\!
% \left[
% \frac{\sigma_g^2}{b^{(t)}}
% \right]
% \!\!\!+\!
% \frac{5\rho^2}{2T}
% \sum_{t=0}^{T-1}
% \!\!\mathbb{E}
% \left[
% \left\|
% \boldsymbol{b}_{\psi}^{(t)}
% \right\|^2
% \right]
% \!+\!\!\frac{5\bar{\chi}^2}{2}\!\!+\!\!
% \frac{L\gamma\rho^2}{T}
% \!\!\sum_{t=0}^{T-1}\!
% \mathbb{E}\!
% \left[
% \frac{V_{\psi}^{(t)}}{b^{(t)}}
% \right].
% \label{eq:main_convergence_bound_batch}
% \end{aligned}$}
% \end{equation}

\textit{Proof:} Taking the conditional expectation and using Assumptions 2 and 3, together with Young's inequality, yields
\begingroup
\setlength{\abovedisplayskip}{2pt}
\setlength{\abovedisplayshortskip}{2pt}
\setlength{\belowdisplayskip}{1pt}
\setlength{\belowdisplayshortskip}{1pt}
\begin{equation}
\resizebox{0.85\linewidth}{!}{$
\begin{aligned}
&\mathbb{E}
\left[
F(\boldsymbol{w}^{(t+1)})
\mid\mathcal{F}_t
\right]
\leq{}
F(\boldsymbol{w}^{(t)})
-
\frac{\gamma}{2}
\left\|
\boldsymbol{M}^{(t)}
\nabla F(\boldsymbol{w}^{(t)})
\right\|^2\\
&+
\frac{5\gamma\rho^2}{4}
\left\|
\boldsymbol{b}_{\psi}^{(t)}
\right\|^2
+
\frac{5\gamma\bar{\chi}^2}{4}
+
\frac{L\gamma^2}{2}
\left(
\frac{\sigma_g^2}{b^{(t)}}
+
\frac{\rho^2 V_{\psi}^{(t)}}{b^{(t)}}
\right).
\label{eq:one_round_descent_batch}
\end{aligned}$}
\end{equation}
\endgroup

Summing \eqref{eq:one_round_descent_batch} over
$t=0,\ldots,T-1$, using
$F(\boldsymbol{w}^{(T)})\geq F^\star$, and dividing both sides by
$\gamma T/2$ establishes \eqref{eq:main_convergence_bound_batch}. The first inequality in \eqref{eq:main_convergence_bound_batch} follows from the
definition of $\boldsymbol{M}^{(t)}$ in \eqref{eq:gradient_selection_matrix}, since the
server-side parameter ${\theta}_0$ is always activated.
\hfill$\blacksquare$

\noindent
\textit{Remark: Interpretation of the convergence metric.}
The leftmost term in \eqref{eq:main_convergence_bound_batch} measures the stationarity of the always-active
server-side model and thus provides a common metric for comparing
view-selection policies, while the masked-gradient term characterizes the
encoders activated in each round. Stationarity of all local encoders
requires an additional view-coverage condition and is beyond our scope.

Combining Theorem 1 with the separable embedding-error bound in \eqref{eq:separable_variance_bound}, we obtain the following policy-comparable
server-side stationarity bound:
\begingroup
\setlength{\abovedisplayskip}{2pt}
\setlength{\abovedisplayshortskip}{2pt}
\setlength{\belowdisplayskip}{1pt}
\setlength{\belowdisplayshortskip}{1pt}
\begin{equation}
\resizebox{0.85\linewidth}{!}{$
\begin{aligned}
&\frac{1}{T}\sum_{t=0}^{T-1}
\mathbb{E}\!\left[
\left\|
\nabla_{{\theta}_0}
F(\boldsymbol{w}^{(t)})
\right\|^2
\right]  \leq{}
\frac{2\Delta_F}{\gamma T}
+
\frac{L\gamma}{T}
\sum_{t=0}^{T-1}
\mathbb{E}
\left[
\frac{\sigma_g^2}{b^{(t)}}
\right]\\
&+
\underbrace{
\frac{5\rho^2}{2T}
\sum_{t=0}^{T-1}
\mathbb{E}
\left[
\left\|
\sum_{k=1}^{K}
\left(
\alpha_k^{(t)}\beta_k^{(t)}-1
\right)
\boldsymbol{\mu}_k^{(t)}
\right\|^2
\right]}_{\text{first-moment shift due to view omission and AirComp mismatch}}\\
&+
\frac{L\gamma\rho^2}{T}
\sum_{t=0}^{T-1}
\mathbb{E}
\left[
\frac{1}{b^{(t)}}
\left(
\sum_{k=1}^{K}
\alpha_k^{(t)}
\left(
C_{k,\mathrm{sense}}^{(t)}
+
C_{k,\mathrm{air}}^{(t)}
\right)
\right.
\right.\\
&\left.
\left.
\qquad\qquad
+
\sum_{k=1}^{K}
(1-\alpha_k^{(t)})\nu_k^2
+
\frac{\sigma_z^2}{\eta^{(t)}}
\right)
\right]+
\frac{5\bar{\chi}^2}{2},
\label{eq:expanded_convergence_bound_batch}
\end{aligned}$}
\end{equation}
\endgroup
Since $\bar{\chi}$ is uniform over the feasible region, the
additional term $5\bar{\chi}^{2}/2$ is independent of the
optimization variables and does not affect the subsequent
optimization. The left-hand side of \eqref{eq:expanded_convergence_bound_batch} evaluates the
gradient of the same server-side objective block in every
round. Therefore, it provides a common stationarity metric
for comparing different view-selection policies.

The bound in \eqref{eq:expanded_convergence_bound_batch} reveals three important
observations. First, the selection-induced first-moment shift
lies outside the $1/b^{(t)}$ scaling. Therefore, although a
larger batch suppresses stochastic-gradient noise and centered
embedding fluctuations, it cannot compensate for the
persistent representation shift caused by view omission or
systematic AirComp mismatch. Consequently, increasing the
batch size cannot substitute for appropriate view selection,
which motivates their joint optimization. Second, the ideal
stochastic-gradient variance, sensing distortion, AirComp
fluctuation, missing-view fluctuation, and channel noise appear
in the variance-related terms scaled by $1/b^{(t)}$. Hence, using a larger sensing batch can reduce the impact
of zero-mean random perturbations and improve convergence
stability. Third,
the squared bias term
$\left\|\sum_{k=1}^{K}
(\alpha_k^{(t)}\beta_k^{(t)}-1)
\boldsymbol{\mu}_k^{(t)}\right\|^{2}$
is nonseparable across devices, so each view's marginal gain
depends on the selected subset.

%\vspace{-4mm}
\section{Convergence-Guided Dynamic View Selection}
%We now apply the analysis from Sec.~\ref{sec:analysis} to algorithm design.

\vspace{-1mm}
\subsection{Problem Formulation for ISCC-VFEEL}
Motivated by \eqref{eq:expanded_convergence_bound_batch}, we define the following per-round convergence-aware
surrogate cost:
\begingroup
\setlength{\abovedisplayskip}{2pt}
\setlength{\abovedisplayshortskip}{2pt}
\setlength{\belowdisplayskip}{1pt}
\setlength{\belowdisplayshortskip}{1pt}
\begin{equation}
\resizebox{0.79\linewidth}{!}{$
\begin{aligned}
&\mathcal{J}^{(t)}
=
\frac{5}{2}
\left\|
\sum_{k=1}^{K}
\left(
\alpha_k^{(t)}\beta_k^{(t)}-1
\right)
{\mu}_k^{(t)}
\right\|^2
+\!
\frac{L\gamma}{b^{(t)}}\!\!
\left[\!
\frac{\sigma_g^2}{\rho^2}\right.\\&
\left.\!\!+\!\!
\sum_{k=1}^{K}\!\!
\alpha_k^{(t)}\!\!
\left(
C_{k,\mathrm{sense}}^{(t)}
\!\!+\!\!
C_{k,\mathrm{air}}^{(t)}
\right)
\!\!+\!\!
\sum_{k=1}^{K}\!\!
\left(1-\alpha_k^{(t)}\right)\nu_k^2
\!+ \!
\frac{\sigma_z^2}{\eta^{(t)}}
\!\right]\!\!.
\end{aligned}$}
\label{eq:convergence_cost}
\end{equation}
\endgroup
In practical implementation, the PS uses
$\mathcal{F}_t$-measurable estimates rather than unavailable
instantaneous embedding statistics. At the beginning of each round,
the channel coefficients are obtained from uplink pilots, and each
device reports a scalar estimate
$\widehat{\delta}_{k,s,(t)}^{2}$ of its current sensing quality through
the control channel. At the end of a participating round, each selected device
locally computes the empirical mean and variance of its
pre-AirComp embeddings and reports them through the same
low-rate digital control link,
while unselected devices retain their cached values. This
control-plane overhead can be incorporated as fixed latency
and energy terms without changing the proposed algorithmic
structure. Accordingly, all unknown quantities in
$\mathcal{J}^{(t)}$ are replaced by their
$\mathcal{F}_t$-measurable estimates. For notational simplicity, the
estimation hats are omitted below.

Based on the convergence bound, we formulate a per-round joint
view-selection, batch-size control, and resource-allocation problem.
Before presenting the optimization problem, we define the AirComp uploading time in round $t$ as
\begingroup
\setlength{\abovedisplayskip}{3pt}
\setlength{\abovedisplayshortskip}{3pt}
\setlength{\belowdisplayskip}{3pt}
\setlength{\belowdisplayshortskip}{3pt}
\begin{equation}
\tau_{\rm com}^{(t)}
=
\left\lceil
\frac{d_z b^{(t)}}{M}
\right\rceil
\tau_{\rm slot},
\label{eq:upload_time}
\end{equation}
\endgroup
where $d_z$ denotes the embedding dimension,  $M$ is the number of
embedding elements transmitted per AirComp slot, and
$\tau_{\rm slot}$ is the duration of one slot. Following \cite{ISCC0}, each embedding element is mapped to one analog symbol. Each transmission resource block has a duration of
$\tau_{\rm slot}=1$ ms and carries $M=14$ analog symbols.
For device $k$, the total pre-round latency in round $t$ is
defined as
\begingroup
\setlength{\abovedisplayskip}{3pt}
\setlength{\abovedisplayshortskip}{3pt}
\setlength{\belowdisplayskip}{3pt}
\setlength{\belowdisplayshortskip}{3pt}
\begin{equation}
D_k^{(t)}
=
b^{(t)}\tau_{k,s}
+
\frac{C_k b^{(t)}}{f_k^{(t)}}
+
\tau_{\rm com}^{(t)},
\label{eq:device_latency}
\end{equation}
\endgroup
where $\tau_{k,s}$ is the sensing time to collect one sample,
$C_k$ is the CPU cycles required to compute one local
embedding, and $f_k^{(t)}$ is the CPU frequency of device $k$. The corresponding per-round energy consumption of device $k$ is
defined as
\begingroup
\setlength{\abovedisplayskip}{4pt}
\setlength{\abovedisplayshortskip}{4pt}
\setlength{\belowdisplayskip}{4pt}
\setlength{\belowdisplayshortskip}{4pt}
\begin{equation}
E_k^{(t)}
=
p_{k,s}^{(t)}b^{(t)}\tau_{k,s}
+
\kappa_k C_k b^{(t)}(f_k^{(t)})^2
+
p_k^{(t)}\tau_{\rm com}^{(t)},
\label{eq:device_energy}
\end{equation}
\endgroup
where $p_{k,s}^{(t)}$ denotes the sensing power to obtain one sensing sample, $\kappa_k$ represents the effective capacitance coefficient that depends on the chip architecture of edge device $k$ \cite{ISCC0, ISCC1}, and $p_k^{(t)}$ represents the AirComp transmit power for device $k$. 

To further account for device lifetime, we define the energy
pressure of device $k$ as
\begingroup
\setlength{\abovedisplayskip}{2pt}
\setlength{\abovedisplayshortskip}{2pt}
\setlength{\belowdisplayskip}{1pt}
\setlength{\belowdisplayshortskip}{1pt}
\begin{equation}
r_k^{(t)}
=
\frac{
\alpha_k^{(t)} E_k^{(t)}
}{
E_{k,\mathrm{rem}}^{(t)}/(T-t)
}.
\label{eq:energy_pressure}
\end{equation}
\endgroup
where $E_{k,\rm rem}^{(t)}$ represents the remaining energy for device $k$ in round $t$, and $T$ is the total number of rounds. We then introduce the
residual-energy penalty
\begingroup
\setlength{\abovedisplayskip}{2pt}
\setlength{\abovedisplayshortskip}{2pt}
\setlength{\belowdisplayskip}{2pt}
\setlength{\belowdisplayshortskip}{2pt}
\begin{equation}
\Phi_E^{(t)}
=
\frac{
\sum_{k=1}^{K}\alpha_k^{(t)}r_k^{(t)}
}{
\sum_{k=1}^{K}\alpha_k^{(t)}
}
+
\omega_E
\max_{k\in\mathcal S^{(t)}}r_k^{(t)}.
\label{eq:individual_overall}
\end{equation}
\endgroup
The first term controls the average energy pressure of the
selected devices, while the second term limits the maximum
energy pressure among the selected devices, preventing any
participating device from being prematurely depleted. Accordingly, the per-round optimization problem can be written as
\begingroup
\setlength{\abovedisplayskip}{2pt}
\setlength{\abovedisplayshortskip}{2pt}
\setlength{\belowdisplayskip}{2pt}
\setlength{\belowdisplayshortskip}{2pt}
\begin{subequations}
\begin{align}
\mathcal{P}_0:
\min_{\boldsymbol{\alpha}^{(t)},\boldsymbol{p}^{(t)},
\boldsymbol{p}_s^{(t)},\eta^{(t)},b^{(t)}}
&\quad
\widetilde{\mathcal{J}}^{(t)}=
\mathcal{J}^{(t)}
+
\lambda_E\Phi_E^{(t)},
\label{eq:p1_objective}
\\
\mathrm{s.t.}\quad
&
\alpha_k^{(t)}\in\{0,1\},
\quad \sum_{k=1}^{K}\alpha_k^{(t)}\geq 1,
\label{C1_binary}
\\
&
b^{(t)}\in\mathcal{B},
\label{C_batch}
\\
&
0\leq p_k^{(t)}
\leq
\alpha_k^{(t)}P_{k,\max}^{\rm tx},
\quad \forall k,
\label{C2_transP}
\\
&
0\leq p_{k,s}^{(t)}
\leq
\alpha_k^{(t)}P_{k,\max}^{\rm sen},
\quad \forall k,
\label{C3_sensingP}
\\
&
\alpha_k^{(t)}D_k^{(t)}
\leq
\tau_{\max}^{(t)},
\quad \forall k,
\label{C4_delay}
\\
&
\alpha_k^{(t)}E_k^{(t)}
\leq
E_{k,\rm rem}^{(t)},
\quad \forall k,
\label{C5_energy}
\\
&
\eta^{(t)}>0.
\label{C6_denoising}
\end{align}
\end{subequations}
\endgroup
In problem $\mathcal{P}_0$, $\lambda_E\geq0$ in \eqref{eq:p1_objective} controls the tradeoff between learning
performance and residual-energy preservation. \eqref{C1_binary} specifies the binary
view-selection decision. \eqref{C_batch} restricts the
sensing batch size to a finite candidate set $\mathcal{B}$.
\eqref{C2_transP} and \eqref{C3_sensingP} impose the uplink transmit
power and sensing power limits, where $P_{k,\max}^{\rm tx}$ and $P_{k,\max}^{\rm sen}$ represent the maximum transmit power and sensing power, respectively.  \eqref{C4_delay} imposes the per-round latency requirement with $\tau_{\rm max}^{(t)}$ denotes the maximum delay.
\eqref{C5_energy} imposes the per-round energy budget, where $E_{k,\rm rem}^{(t)}$ represents the remaining energy for device $k$ in round $t$. Finally,
\eqref{C6_denoising} ensures that the AirComp denoising factor is
positive.
The parameters $d_z$, $M$, $\tau_{\rm slot}$, $\tau_{k,s}$, $C_k$,
$\kappa_k$, and $f_k^{(t)}$ are treated as given system parameters \cite{ISCC0,ISCC1}.
The optimization variables are the view-selection vector
$\boldsymbol{\alpha}^{(t)}$, the sensing batch size $b^{(t)}$, the
uplink transmit-power vector $\boldsymbol{p}^{(t)}$, the sensing-power
vector $\boldsymbol{p}_s^{(t)}$, and the AirComp denoising factor
$\eta^{(t)}$.
\vspace{-0.9em}
\subsection{Dynamic View Selection and ISCC Resource Optimization}
Problem $\mathcal{P}_0$ is difficult to solve optimally because the
binary view-selection variables are coupled with the continuous sensing,
computing, and AirComp resource variables. The convergence bound in
\eqref{eq:expanded_convergence_bound_batch} provides the key design
principle for handling this coupling. Specifically, adding a view may
reduce the missing-view bias, but it may also increase the sensing
distortion, AirComp misalignment, channel noise, latency, and energy
consumption. Therefore, a view should not be selected merely because it is
available or individually informative. Instead, it should be selected only
when its marginal contribution reduces the optimized convergence-aware
cost after resource allocation.

\begin{algorithm}[!t]
\small
\SetAlgoLined
\DontPrintSemicolon
\caption{Inner-layer ISCC resource optimization}
\label{alg:resource_allocation}

$\widetilde{\mathcal{J}}_{\min}^{(t)} (\mathcal{S}^{(t)})\leftarrow +\infty$\;

\ForEach{$b \in \mathcal{B}$}{
    Initialize the inner iteration index $\ell \leftarrow 0$\;
    Evaluate the initial objective $\widetilde{\mathcal{J}}_{0}^{(t)}(\mathcal{S}^{(t)})$\;
    \Repeat{$\widetilde{\mathcal{J}}_{\ell-1}^{(t)} - \widetilde{\mathcal{J}}_{\ell}^{(t)} \leq \epsilon_{\rm in}$ \textbf{or} $\ell \geq \ell_{\max}$}{
        $\ell \leftarrow \ell + 1$\;
        \ForEach{$k \in \mathcal{S}^{(t)}$}{
            Search $p_{k,s}^{(t)}$ over $\mathcal{P}_{k,s}^{\rm cand}$\;
            For each $p_{k,s}^{(t)}$, update $p_k^{(t)\star}$ according to \eqref{eq:max_feasible_tx_power} and \eqref{eq:tx_power_update}\;
            Select $(p_k^{(t)\star}, p_{k,s}^{(t)\star})$ with the smallest $\widetilde{\mathcal{J}}^{(t)}(\mathcal{S}^{(t)})$\;
            Retain the current $(p_k^{(t)\star}, p_{k,s}^{(t)\star})$ pair if no candidate decreases $\widetilde{\mathcal{J}}^{(t)}(\mathcal{S}^{(t)})$\;
        }
        Update $\eta^{(t)}$ by a one-dimensional search\;
        Compute $\beta_k^{(t)} = h_k^{(t)}\sqrt{p_k^{(t)}}/\sqrt{\eta^{(t)}}$ and evaluate $\widetilde{\mathcal{J}}_{\ell}^{(t)}(\mathcal{S}^{(t)})$\;
    }
    \If{$\widetilde{\mathcal{J}}_{\ell}^{(t)} (\mathcal{S}^{(t)})< \widetilde{\mathcal{J}}_{\min}^{(t)}(\mathcal{S}^{(t)})$}{
        $\widetilde{\mathcal{J}}_{\min}^{(t)}(\mathcal{S}^{(t)}) \leftarrow \widetilde{\mathcal{J}}_{\ell}^{(t)}(\mathcal{S}^{(t)})$\;
        Store $b$, $\eta^{(t)}$, $\boldsymbol{p}^{(t)}$, and $\boldsymbol{p}_s^{(t)}$\;
    }
}
\KwRet{the obtained $b^{(t)}$, $\boldsymbol{p}^{(t)}$, $\boldsymbol{p}_s^{(t)}$, $\eta^{(t)}$, and $\widetilde{\mathcal{J}}_{\min}^{(t)}(\mathcal{S}^{(t)})$}
\end{algorithm}

Based on this observation, we approximately solve $\mathcal{P}_0$ through a two-layer
procedure. The outer layer
performs dynamic view selection, while the inner
layer optimizes the resource variables for each candidate selected view
set. 
Specifically, for the inner resource-allocation problem, with a given view set $\mathcal{S}^{(t)}$, the binary variables are
fixed, and the remaining problem becomes a resource-allocation problem over
$b^{(t)}$, $\boldsymbol{p}^{(t)}$, $\boldsymbol{p}_s^{(t)}$, and
$\eta^{(t)}$. We first optimize the batch
size by enumeration. Since the sensing batch size is an integer in
practical systems, we restrict it to a finite candidate set
$\mathcal{B}$. For each $b\in\mathcal{B}$, the latency and energy feasibility of the selected devices are checked. If a candidate batch size
violates the constraints, it is discarded. For a feasible batch size, the
continuous variables are optimized by block-coordinate updates. With $\eta^{(t)}$ fixed, we search $p_{k,s}^{(t)}$ over a bounded
candidate set $\mathcal{P}_{k,s}^{\rm cand}$, which contains
geometrically sampled values in
$(0,P_{k,\max}^{\rm sen}]$. For fixed $b^{(t)}$,
$p_{k,s}^{(t)}$, and $\eta^{(t)}$, the maximum feasible transmit power
is
\begingroup
\setlength{\abovedisplayskip}{2pt}
\setlength{\abovedisplayshortskip}{2pt}
\setlength{\belowdisplayskip}{1pt}
\setlength{\belowdisplayshortskip}{1pt}
\begin{equation}
\label{eq:max_feasible_tx_power}
\bar p_k^{(t)}
\!\!\!=\!\!\!
\left[
\min\!\!
\left\{\!\!
P_{k,\max}^{\rm tx},
\frac{
E_{k,\rm rem}^{(t)}
\!\!\!\!-\!
p_{k,s}^{(t)}b^{(t)}\tau_{k,s}
\!\!-\!
\kappa_k C_k b^{(t)}(f_k^{(t)})^2
}{
\tau_{\rm com}^{(t)}
}
\!\!\right\}
\!\right]^+ \!\!\!\!\!\!,
\end{equation}
\endgroup
where $[x]^+=\max\{x,0\}$. For each candidate sensing power, the
transmit power is optimized over its complete feasible interval as
\begingroup
\setlength{\abovedisplayskip}{2pt}
\setlength{\abovedisplayshortskip}{2pt}
\setlength{\belowdisplayskip}{1pt}
\setlength{\belowdisplayshortskip}{1pt}
\begin{equation}
\label{eq:tx_power_update}
p_k^{(t)\star}
\!=\!
\arg\!\!\min_{0\leq p\leq\bar p_k^{(t)}}
\widetilde{\mathcal{J}}^{(t)}
\left(
p;
\boldsymbol{p}_{-k}^{(t)},
\boldsymbol{p}_s^{(t)},
\eta^{(t)},
b^{(t)},
\mathcal{S}^{(t)}
\right),
\end{equation}
\endgroup
which is solved by a bounded one-dimensional search. Here, $\boldsymbol{p}_{-k}^{(t)}$ denotes the transmit-power vector excluding the $k$-th component, which is kept fixed when updating $p_k^{(t)}$. Among all
candidate sensing powers, we retain the feasible pair
$(p_k^{(t)\star},p_{k,s}^{(t)\star})$ yielding the smallest objective value
under the current $\eta^{(t)}$ and $b^{(t)}$. With the power variables
fixed, the denoising factor $\eta^{(t)}$ is updated by another
one-dimensional search that balances AirComp alignment error and
channel-noise amplification. The block-coordinate updates are repeated
until convergence. Finally, among all feasible batch sizes, the
configuration yielding the smallest objective value is returned with
the corresponding $\boldsymbol{p}^{(t)}$,
$\boldsymbol{p}_s^{(t)}$, and $\eta^{(t)}$.

Let
$\widetilde{\mathcal{J}}^{(t)}_{\rm min}(\mathcal{S}^{(t)})$
denote the locally optimized cost returned by Algorithm~1.
This optimized cost is then used to evaluate whether adding a candidate
view is beneficial. The
marginal convergence gain of adding view $k$ is defined as
\begingroup
\setlength{\abovedisplayskip}{2pt}
\setlength{\abovedisplayshortskip}{2pt}
\setlength{\belowdisplayskip}{1pt}
\setlength{\belowdisplayshortskip}{1pt}
\begin{equation}
\Delta_k^{(t)}(\mathcal{S}_k^{(t)})
=
\widetilde{\mathcal{J}}^{(t)}_{\rm min}(\mathcal{S}^{(t)})
-
\widetilde{\mathcal{J}}^{(t)}_{\rm min}(\mathcal{S}^{(t)}\cup\{k\}).
\end{equation}
\endgroup
The candidate view with the largest positive marginal gain is selected,
i.e.,
$
k^\star
=
\arg\max_{k\in\mathcal{K}_{\rm f}^{(t)}\setminus\mathcal{S}^{(t)}}
\Delta_k^{(t)}(\mathcal{S}_k^{(t)}),
$
where $\mathcal{K}_{\rm f}^{(t)}$ denotes the feasible candidate set under the current latency and energy budgets. The algorithm is initialized with the feasible singleton set yielding
the smallest resource-optimized cost and then greedily adds views with
positive marginal gains. For each candidate view
$k\in\mathcal{K}_{\rm f}^{(t)}\setminus\mathcal{S}^{(t)}$, it forms a
temporary set $\mathcal{S}^{(t)}\cup\{k\}$, solves the inner
resource-allocation problem, and computes the marginal convergence gain
$\Delta_k^{(t)}(\mathcal{S}^{(t)})$. The next view to be added is the one
with the largest positive marginal gain. Algorithms~\ref{alg:resource_allocation} and~\ref{alg:view_selection} summarize the inner resource-allocation and outer
view-selection procedures, respectively. 
\begin{algorithm}[!t]
\small
\SetAlgoLined
\DontPrintSemicolon
\caption{Outer-layer dynamic view selection}
\label{alg:view_selection}

\ForEach{$k \in \mathcal{K}_f^{(t)}$}{
    Obtain $\widetilde{\mathcal{J}}^{(t)}_{\rm min}(\{k\})$ by Algorithm~1\;
}
$k_0 \leftarrow \arg\min_{k\in\mathcal{K}_f^{(t)}} \widetilde{\mathcal{J}}_{\rm min}^{(t)}(\{k\})$\;
$\mathcal{S}^{(t)} \leftarrow \{k_0\}$\;
$\widetilde{\mathcal{J}}_{\rm min}^{(t)}(\mathcal{S}^{(t)}) \leftarrow \widetilde{\mathcal{J}}_{\rm min}^{(t)}(\{k_0\})$\;

\Repeat{$\Delta_{k^\star}^{(t)}(\mathcal{S}^{(t)}_{k^\star})  \leq 0$ }{
    \ForEach{$k \in \mathcal{K}_{\rm f}^{(t)} \setminus \mathcal{S}^{(t)}$}{
        $\mathcal{S}_k^{(t)} \leftarrow \mathcal{S}^{(t)} \cup \{k\}$\;
        Obtain $\widetilde{\mathcal{J}}_{\rm min}^{(t)}(\mathcal{S}_k^{(t)})$ by Algorithm~\ref{alg:resource_allocation}\;
        $\Delta_k^{(t)}(\mathcal{S}_k^{(t)}) \leftarrow \widetilde{\mathcal{J}}^{(t)}_{\rm min}(\mathcal{S}^{(t)}) - \widetilde{\mathcal{J}}^{(t)}_{\rm min}(\mathcal{S}_k^{(t)})$\;
    }
    % $k^\star \leftarrow \arg\max_{k\in\mathcal{K}_{\rm f}^{(t)}\setminus\mathcal{S}^{(t)}} \Delta_k^{(t)}$
    $k^\star
=
\arg\max_{k\in\mathcal K_f^{(t)}\setminus\mathcal S^{(t)}}
\Delta_k^{(t)}\!\left(\mathcal S^{(t)}_k\right).$\;
    \If{$\Delta_{k^\star}^{(t)}(\mathcal{S}^{(t)}_{k^\star})  > 0$}{
        $\mathcal{S}^{(t)} \leftarrow \mathcal{S}^{(t)} \cup \{k^\star\}$\;
        Update $\widetilde{\mathcal{J}}_{\rm min}^{(t)}(\mathcal{S}^{(t)}) \leftarrow \widetilde{\mathcal{J}}^{(t)}_{\rm min}(\mathcal{S}_{k^\star}^{(t)})$\;
    }
}
Refine resource allocation for final $\mathcal{S}^{(t)}$ by Algorithm~\ref{alg:resource_allocation}\;
\KwRet{$\mathcal{S}^{(t)}$}
\end{algorithm} 
% \begin{figure}[!t]
% \vspace{-3mm}
%     \centering
%  \includegraphics[width=\columnwidth]{figure/alg1.pdf}
%     \caption{Proposed two-layer view-selection and resource-allocation procedure.}
%     \label{fig:algorithm_block}
% \end{figure}
Each coordinate update is accepted only when it decreases the objective.
Hence, Algorithm~\ref{alg:resource_allocation} generates a non-increasing objective sequence, which
converges in value because the objective is lower bounded. Since Algorithm~\ref{alg:view_selection} starts from a singleton view set and adds at most one
new view per iteration, it terminates after at most $K-1$ additions.

 \section{Performance Evaluation}
 
%  \begin{table}[t]
% \centering
% \caption{Simulation Parameter Settings}
% \label{tab:simulation_parameters}
% \resizebox{\columnwidth}{!}{%
% \begin{tabular}{c|c|c}
% \hline
% \textbf{Parameter} & \textbf{Description} & \textbf{Value} \\
% \hline
% $K$ & Number of sensing devices & $8$ \\
% \hline
% $P_{k,\max}^{\rm tx}$ & Maximum transmit power of device $k$ & $0.05$ W \\
% \hline
% $P_{k,\max}^{\rm sen}$ & Maximum sensing power of device $k$ & $0.05$ W \\
% \hline
% $E_{k,\rm ini}$ & Initial energy budget of device $k$ & $3000$ J \\
% \hline
% $\sigma_z^2$ & Channel noise variance & $10^{-9}$ \\
% \hline
% $\tau_{k,s}$ & Sensing time per sample & $0.5$ s \\
% \hline
% % $\tau_{\rm com}$ & AirComp transmission time & $0.02$ s \\
% % \hline
% $\tau_{\rm max}^{(t)}$ & Pre-transmission latency budget& $100$ s \\
% \hline
% $C_k$ & CPU cycles for one sample & $10^7$ \\
% \hline
% $f_k$ & CPU frequency of device $k$ & $2\times10^9$ Hz \\
% \hline
% $\kappa_k$ & Effective capacitance coefficient & $10^{-26}$ \\
% \hline
% % $\gamma$ & Learning rate & $10^{-3}$ \\
% % \hline
% $\mathcal{B}$ & Candidate mini-batch sizes& $\lbrace16, 32, 64, 128 \rbrace$ \\
% \hline
% $\omega_E$ &Tradeoff factor in \eqref{eq:individual_overall} & $0.5$ \\
% \hline
% $\lambda_E$ &  Tradeoff factor in \eqref{eq:energy_aware_cost}& $0.8$ \\
% \hline
% \end{tabular}%
% }
% \end{table}

 \subsection{Experiment Settings}
 Following the established evaluation protocol in closely related
ISCC-enabled VFEEL study~\cite{ISCC0}, we adopt the wireless human-motion recognition benchmark in \cite{simu_set0,simu_set1,ISCC1}. The sensing task is to classify five different human motions, i.e., standing, adult pacing, child pacing, adult walking and child walking. Each local device uses a three-block convolutional encoder, while the server uses a two-layer classifier. The embedding dimension is $d_z=64$. 
In the simulation, the wireless channels from edge devices to PS follow independent and identically distributed (i.i.d.) Rayleigh fading
over different rounds, and the path loss is $10^{-3}$. We consider $K=8$ sensing devices, each with a maximum transmit power
$P_{k,\max}^{\rm tx}=0.05$~W and a maximum sensing power
$P_{k,\max}^{\rm sen}=0.05$~W. The channel noise variance is
$\sigma_z^2=10^{-9}$, and each device has an initial energy budget
$E_{k,\rm ini}=3000$~J. The sensing time per sample is
$\tau_{k,s}=0.5$~s, and the pre-transmission latency budget is
$\tau_{\max}^{(t)}=100$~s. Processing one sample requires
$C_k=10^7$ CPU cycles, with a CPU frequency $f_k=2\times10^9$~Hz and
an effective capacitance coefficient $\kappa_k=10^{-26}$. 
The candidate mini-batch size set is $\mathcal{B}=\{16,32,64,128\}$, and
the tradeoff factors in \eqref{eq:individual_overall} and
\eqref{eq:p1_objective} are set to $\omega_E=0.5$ and
$\lambda_E=0.8$, respectively. Unless otherwise stated, the proposed scheme uses online cached
statistics initialized during a short warm-up stage; cached statistics
are retained for unselected devices. The first $T_w=5$ rounds use full-view participation to initialize
the cached embedding statistics of all devices. For $t>T_w$, view
selection in round $t$ relies only on the statistics available before
that round. After completing round $t$, the cache entries of the
selected devices are updated using their newly observed embeddings and
become available in round $t+1$. The cache entries of unselected devices
retain their most recently observed values.

\subsection{Performance Evaluation of the Proposed Scheme}
\subsubsection{Robustness of the Proposed Scheme}
\begin{figure}[t!]
\vspace{-4mm}
    \centering
\includegraphics[width=0.95\linewidth]{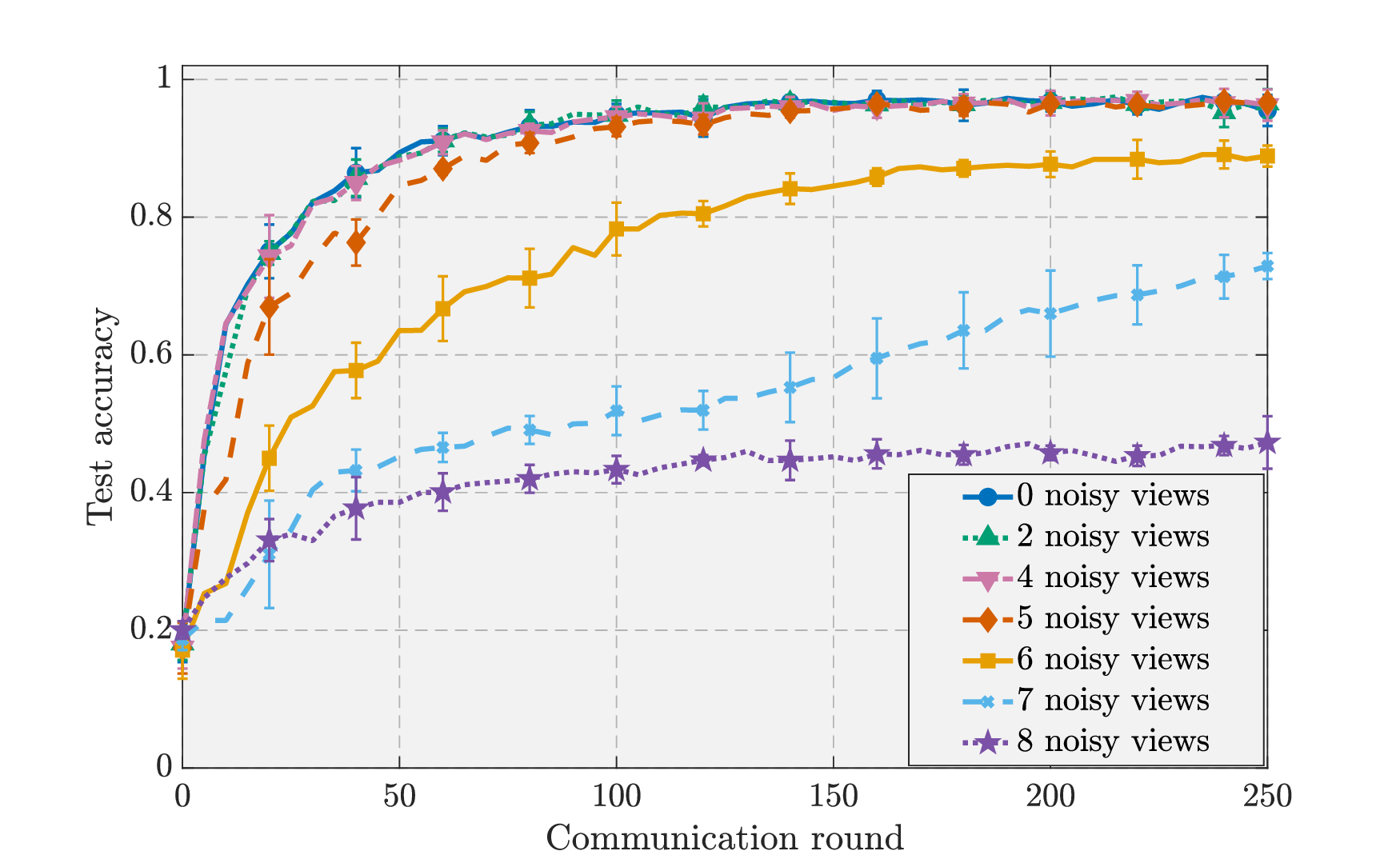}
   \caption{Test accuracy under different numbers of noisy views.}
    \label{fig:viewacc}
\end{figure}

We first evaluate the robustness of the proposed scheme under different
numbers of noisy views. In each communication round, a prescribed number of views are randomly selected as noisy views. These noisy views suffer from larger sensing distortion and poorer wireless aggregation quality.  The normalized sensing-distortion standard deviations of clean and noisy views are independently sampled from
$\delta_{\rm clean}^{(t)}\sim\operatorname{Unif}(0.02,0.1)$ and
$\delta_{\rm noisy}^{(t)}\sim\operatorname{Unif}(0.2,0.5)$,
respectively. Poor AirComp conditions are generated by
multiplying their Rayleigh-fading channel amplitudes by degradation
factors drawn from $\operatorname{Unif}(0.1,0.4)$. The noisy-view labels used to generate the simulated impairments are
not provided to the selection algorithm. Before each selection, device
$k$ reports only an estimate of its current sensing-distortion level
$\widehat{\delta}_{k,s,(t)}^{2}$. The embedding mean and variance required
by the convergence-aware objective are taken from the online cache as
described before. Therefore, view selection is performed using
observable quality indicators and historical embedding statistics,
rather than oracle knowledge of the noisy-view identities. Fig.~\ref{fig:viewacc} shows the test accuracy of the proposed scheme
when the number of noisy views varies. When there are no noisy views or
only few noisy views, the proposed scheme achieves high and stable test
accuracy. As the number of noisy views increases, the performance degrades, especially when 6 noisy views
are present. This behavior is expected because a larger number of corrupted views makes it more difficult to identify a reliable subset in each round and increases the probability that noisy embeddings affect the fused
representation. Nevertheless, the proposed scheme remains effective under
moderate corruption levels, which demonstrates its robustness to
time-varying sensing and communication impairments. 

To evaluate the solution quality and computational efficiency of the
proposed greedy view-selection algorithm, we compare it with exhaustive
view-set enumeration using the same inner resource-allocation procedure.
As reported in Table~\ref{tab:greedy_exhaustive}, the proposed algorithm
achieves an average relative objective gap of only
$0.31\%\scriptstyle{\pm 0.27\%}$, with the gap remaining below $1\%$ in $96.67\%$ of
the sampled rounds. Meanwhile, it reduces the average per-round runtime
from $805.64$~ms to $91.86$~ms. These results demonstrate that the proposed algorithm achieves near-exhaustive solution quality with substantially lower computational cost.

\begin{table}[t]
\vspace{-2mm}
\centering
\caption{Proposed greedy versus exhaustive view selection}
\label{tab:greedy_exhaustive}
\setlength{\tabcolsep}{3pt}
\begin{tabular}{lccc}
\hline
Method & Rel. gap (\%) & Gap $\leq1\%$ (\%) & Time/round (ms)\\
\hline
Exhaustive enumeration & -- & -- & $805.64 \scriptstyle{\pm 10.96}$ \\
Proposed greedy & $0.31 \scriptstyle{\pm 0.27}$ & 96.67 & $91.86 \scriptstyle{\pm 2.69}$ \\
\hline
\end{tabular}
\vspace{0.3mm}

\begin{minipage}{0.95\linewidth}
\scriptsize
\textit{Note:} $\mathrm{Rel.~gap}=|(\mathcal{J}_{\rm Pro.}
-\mathcal{J}_{\rm exh})|/|\mathcal{J}_{\rm exh}|\times100\%$, where
$\mathcal{J}_{\rm exh}$ is obtained by exhaustive view set enumeration.
\end{minipage}
\end{table}

% \begin{table}[!t]
% \vspace{-2mm}
% \centering
% \caption{Ablation study of the proposed scheme}
% \label{tab:ablation}
% \begin{tabular}{lc}
% \hline
% \textbf{Scheme} & \textbf{Final Acc.}  \\
% \hline
% w/o AirComp-aware optimization term & 0.7288 ${\scriptstyle \pm \ 0.0147}$   \\
% w/o sensing-aware optimization term & 0.5597 ${\scriptstyle \pm \ 0.0134}$    \\
% w/o energy-aware penalty term& 0.8747 ${\scriptstyle \pm \ 0.0116}$    \\
% w/o batch-size optimization & 0.6094 ${\scriptstyle \pm \ 0.0278}$  \\
% w/o denoising-factor optimization &0.7090 ${\scriptstyle \pm \ 0.0368}$  \\
% Proposed scheme &0.9765 ${\scriptstyle \pm \ 0.0354}$  \\
% \hline
% \end{tabular}
% \vspace{1mm}
% \begin{minipage}{0.78\linewidth}
% \scriptsize
% \textit{Note:} For the batch-size ablation, we fix $b=64$; for the denoising-factor ablation, we fix  $\eta=1.0e-07$.
% \end{minipage}
% \end{table}
\begin{table}[!t]
\centering
\vspace{-3mm}
\caption{Ablation study of the proposed scheme}
\label{tab:ablation}
\begin{tabularx}{\linewidth}{Xcc}
\toprule
\textbf{Scheme} & \textbf{Final Acc.} & \textbf{$\Delta$ (\%)} \\
\midrule
w/o AirComp-aware optimization term  & $0.7288 \scriptstyle{\pm0.0147}$ & $-25.37$ \\
w/o sensing-aware optimization term  & $0.5597 \scriptstyle{\pm0.0134}$ & $-42.68$ \\
w/o energy-aware penalty term        & $0.8747 \scriptstyle{\pm0.0116}$ & $-10.42$ \\
w/o batch-size optimization          & $0.6094 \scriptstyle{\pm0.0278}$ & $-37.59$ \\
w/o denoising-factor optimization    & $0.7090 \scriptstyle{\pm0.0368}$ & $-27.39$ \\
\textbf{Proposed scheme}             & $\mathbf{0.9765} \scriptstyle{\mathbf{\pm0.0354}}$ & \textbf{--} \\
\bottomrule
\end{tabularx}
\vspace{1mm}
\begin{minipage}{0.95\linewidth}
\scriptsize
\textit{Note:} For the batch-size ablation, we fix $b=64$; for the denoising-factor ablation, we fix $\eta = 1.0\mathrm{e}{-07}$. $\Delta = \left((\text{Proposed}-\text{Ablation})/\text{Proposed}\right) \times 100\%$ denotes the relative accuracy drop with respect to the proposed scheme.
\end{minipage}
 \vspace{-0.6em}
\end{table}

\subsubsection{Ablation Study}
We next conduct an ablation study with four randomly selected noisy views
per round. All variants use the same power, latency, and energy constraints
and differ only in one removed component: AirComp awareness, sensing
awareness, residual-energy awareness, batch-size optimization, or
denoising-factor optimization. As shown in Table~\ref{tab:ablation}, the
proposed scheme achieves the highest final accuracy. Removing the
sensing-aware term causes the largest degradation, while removing the
AirComp-aware term or denoising-factor optimization also reduces
performance. All the above results highlight the importance of jointly adapting view
selection and aggregation to sensing and channel conditions.

% We next conduct an ablation study to quantify the contribution of each
% design component. The number of noisy views is fixed to four, and the
% specific noisy views are randomly generated in each communication round. We compare the proposed scheme with five ablated variants. In all
% variants, the same power, latency, and energy constraints are enforced
% for feasibility. The variants differ only in the convergence-aware
% selection objective: ``w/o AirComp-aware term'' removes the AirComp-error
% term from the objective; ``w/o sensing-aware term'' removes the
% sensing-distortion term; ``w/o energy-aware selection'' keeps the energy
% constraint but removes the remaining-energy-aware preference from the
% selection metric; ``w/o batch-size optimization'' fixes the batch size;
% and ``w/o denoising-factor optimization'' fixes the AirComp denoising
% factor to a constant value. Table~\ref{tab:ablation} shows that the proposed scheme achieves the
% highest final accuracy among all variants. Removing the sensing-aware
% term causes the most severe performance degradation, which indicates that
% highly corrupted sensing views can significantly harm the fused embedding
% if they are not excluded. Removing the AirComp-aware term or the
% denoising-factor optimization also reduces the accuracy, confirming the
% importance of adapting the selection and aggregation strategy to
% time-varying wireless channels.

\subsection{Comparison with Benchmarks}

To verify the performance of the proposed dynamic view selection scheme for ISCC-enabled VFEEL, the following benchmark schemes are considered for performance comparisons. For fairness, all benchmark schemes adopt the same resource allocation method as proposed in this work, while they differ only in the view-selection criterion.
\begin{itemize}
\item \textbf{All-view participation:} all devices participate in each communication round~\cite{ISCC0}.
\item \textbf{Sensing-noise-aware selection:} views (devices) with large sensing distortion are excluded first.
\item \textbf{AirComp-noise-aware selection:} views with severe AirComp aggregation distortion are excluded first.
\item \textbf{Informativeness-based (Info.-based) selection:} participating view subsets are selected using group-tested mutual-information
scores \cite{mutual_infor}.
\item \textbf{Proposed scheme without sustainable-energy penalty (Pro. w/o SEP):} remove the residual-energy penalty \eqref{eq:individual_overall} from the objective function.
\end{itemize}

\begin{figure}[t]
  \vspace{-3mm}
    \centering
\includegraphics[width=0.95\linewidth]{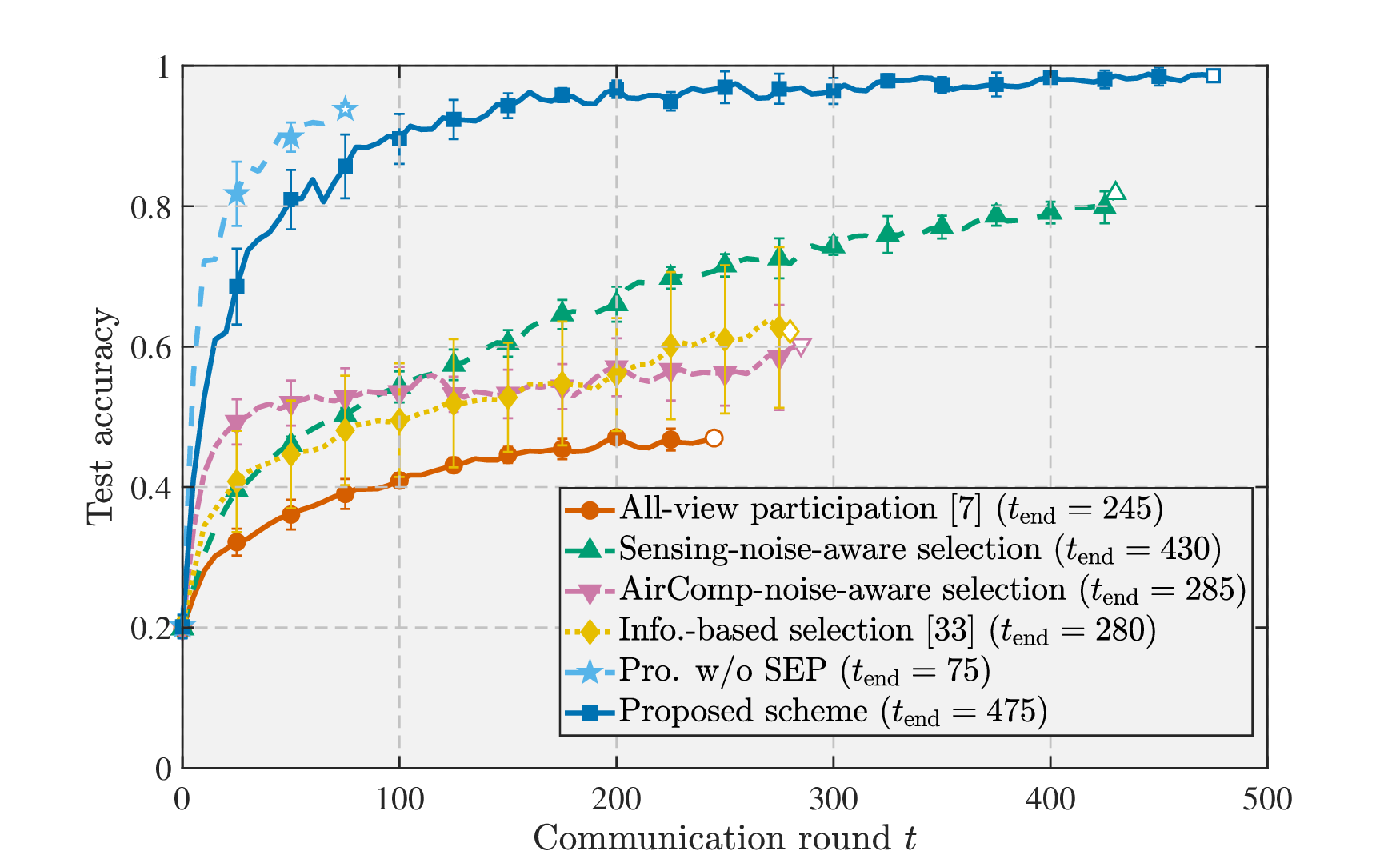}
\vspace{-3mm}
    \caption{Test accuracies and the stopping rounds due to energy depletion for the proposed scheme and benchmark schemes.} 
    \label{fig:comacc}
\end{figure}

\begin{figure}[t]
\vspace{-3mm}
    \centering
\includegraphics[trim=0mm 7mm 0mm 7mm, clip, width=\linewidth]{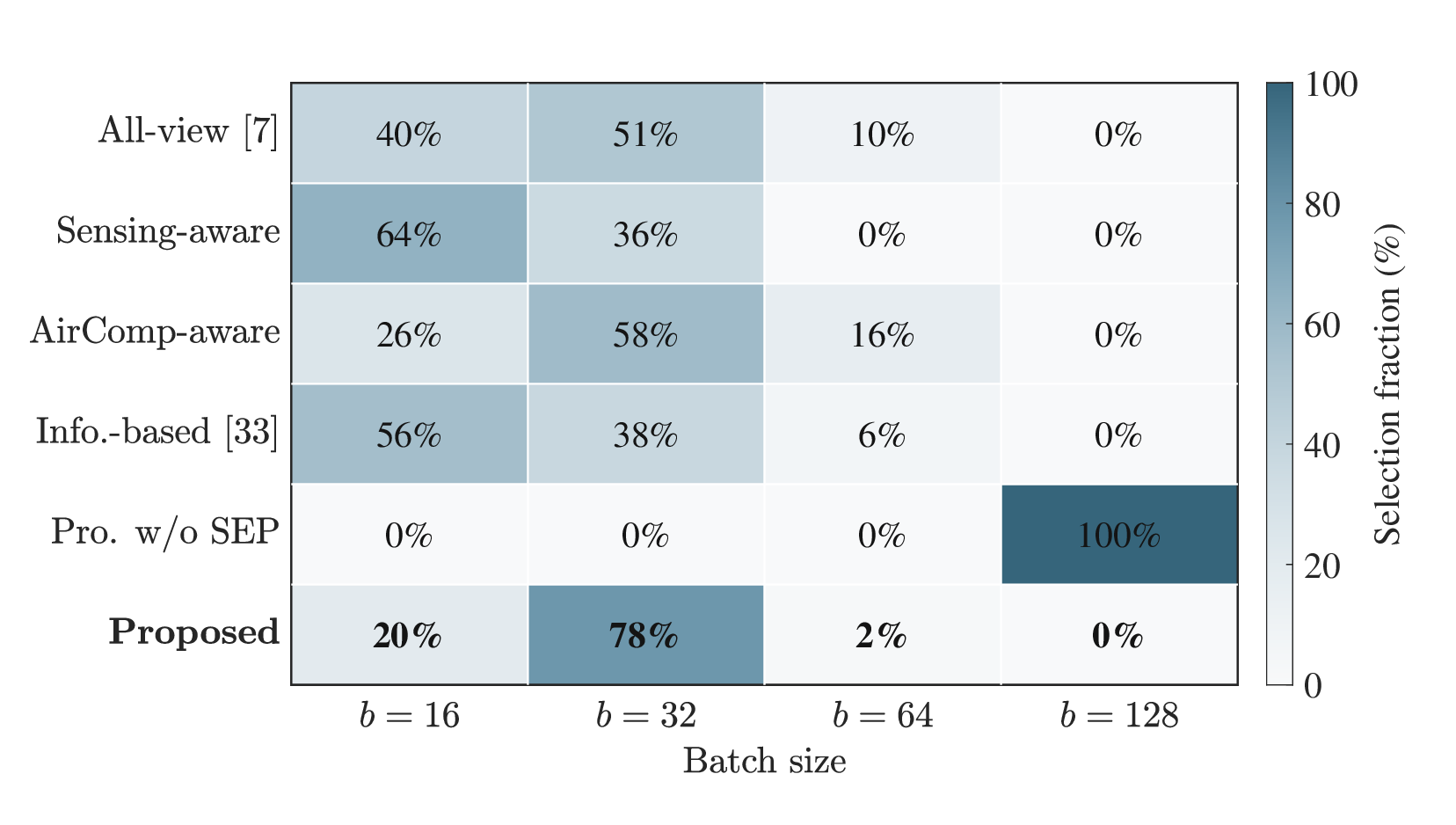}
\vspace{-3mm}
    \caption{Fraction of the selected batch size in different benchmark schemes.}
    \label{fig:batch_distribution}
\end{figure}
% Fig.~\ref{fig:comacc} and Fig.~\ref{fig:batch_distribution} jointly evaluate
% the test accuracy, training lifetime, and batch-size decisions. The
% stopping round in Fig.~\ref{fig:comacc} is the first round in which at
% least one seed becomes infeasible because of energy depletion. The
% proposed scheme achieves the highest accuracy and remains feasible until
% round 475, whereas all-view participation stops at round 245 with only
% about $0.47$ accuracy. This shows that full participation can introduce
% sensing and AirComp distortions while consuming unnecessary energy.
% Unlike the single-criterion benchmarks, the proposed objective jointly
% balances missing-view bias, sensing distortion, AirComp error, and
% resource consumption, thereby selecting reliable and resource-efficient
% view subsets. The comparison with the variant without the SEP further demonstrates the benefit of \eqref{eq:individual_overall}.
% As shown in Fig.~\ref{fig:batch_distribution}, removing SEP causes
% $b=128$ to be selected in every feasible round, resulting in rapid
% initial convergence but early energy depletion. In contrast, the proposed
% scheme selects $b=32$, $b=16$, and $b=64$ in $78\%$, $20\%$, and $2\%$
% of the feasible rounds, respectively. The sustainable energy penalty thus discourages short-sighted resource decisions and balances the immediate variance-reduction benefit of a larger batch against the energy required for future communication rounds.
Figs.~\ref{fig:comacc} and
\ref{fig:batch_distribution} evaluate the learning accuracy, training
lifetime, and batch-size decisions of the proposed scheme and the
benchmarks. In Fig.~\ref{fig:comacc}, the stopping round reported in the legend denotes the first round in which at least one random seed becomes infeasible because of insufficient energy. The proposed scheme achieves the highest test accuracy, and remains feasible until communication round 475. In comparison, all-view participation stops at round 245 and attains
only about $0.47$ accuracy. This confirms that activating more views does not necessarily improve VFEEL: low-quality views can corrupt the
fused embedding through sensing and AirComp distortions while consuming
additional ISCC resources. The single-criterion selection benchmarks improve only part of this tradeoff.  Consequently, these schemes achieve lower accuracy and terminate earlier than the
proposed method. The comparison between the proposed scheme and its variant without the SEP further demonstrates the role of energy-aware control we defined in \eqref{eq:individual_overall}. Without the SEP, the optimizer selects the largest batch size
$b=128$ in every feasible round, as shown in Fig.~\ref{fig:batch_distribution}. Although this aggressive policy yields rapid initial convergence, it
incurs excessive per-round sensing, computation, and
transmission energy consumption. In contrast, the proposed
scheme selects $b=32$ in $78\%$ of the feasible rounds,
indicating that it serves as the dominant operating point in
the evaluated setting. This moderate batch size provides
substantial $1/b^{(t)}$-based suppression of stochastic and
embedding-error variance without the severe energy drain of
$b=128$. More generally, the SEP encourages the optimizer to
select the smallest batch size that provides sufficient
variance reduction under the current latency and residual-energy conditions, thereby avoiding short-sighted resource decisions.

\begin{figure}[t]
    \centering
    \vspace{-3mm}
    \includegraphics[width=\linewidth]{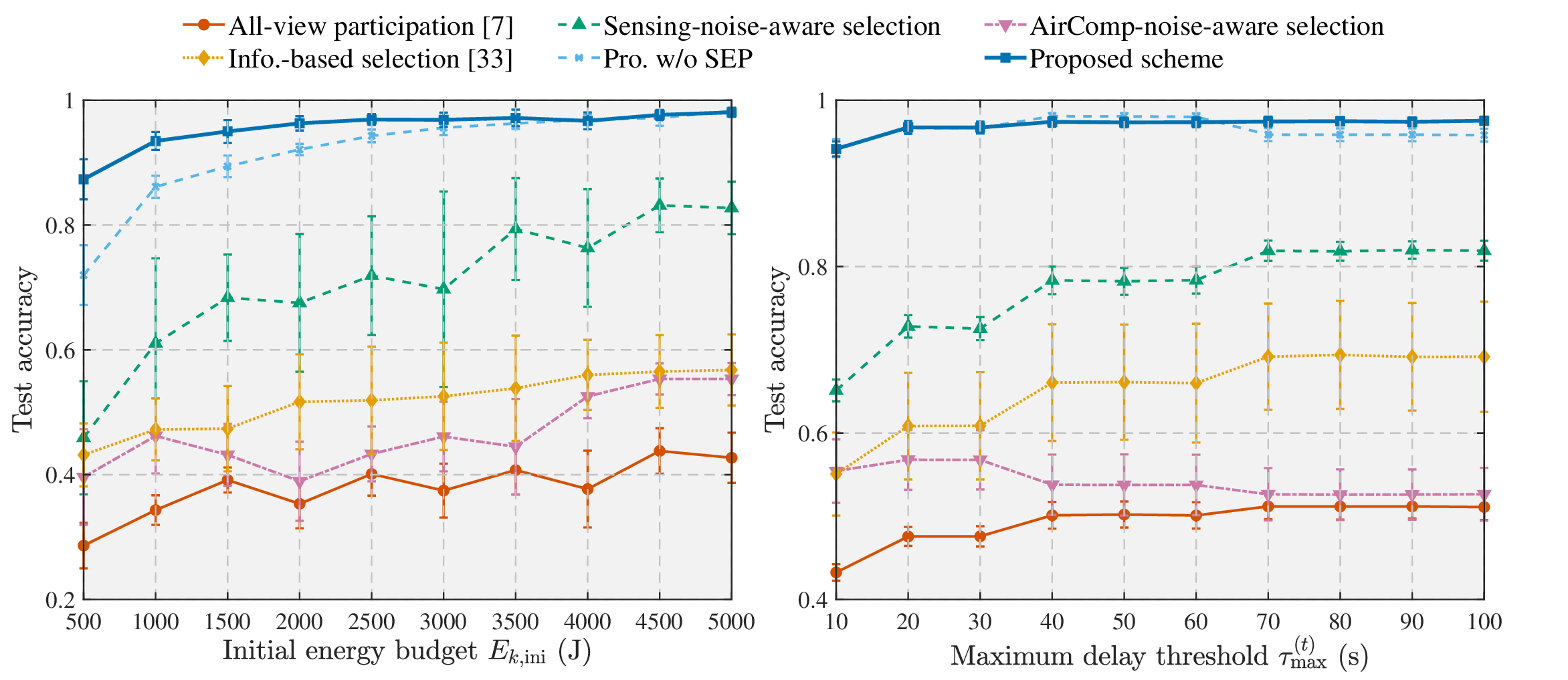}
    
    \vspace{-2mm}
    \makebox[0.49\linewidth][c]{%
        \footnotesize\textbf{(a)} Initial energy budget}
    \hfill
    \makebox[0.49\linewidth][c]{%
        \footnotesize\textbf{(b)} Maximum delay threshold}

    \vspace{-2mm}
    \caption{Test accuracy versus (a) the initial energy budget with
    $\tau_{\max}^{(t)}=100$~s and (b) the maximum delay threshold with
    $E_{k,\mathrm{ini}}=3000$~J.}
    \label{fig:delayenergy}
\end{figure}

Fig.~\ref{fig:delayenergy} evaluates the impact of the initial energy
budget and maximum delay threshold on test accuracy. The proposed scheme
consistently achieves the highest accuracy under different energy and
delay constraints. In Fig.~\ref{fig:delayenergy}~(a), the SEP is particularly beneficial under limited energy budgets, as it avoids short-sighted resource allocation and preserves device
participation over the remaining training rounds. In
Fig.~\ref{fig:delayenergy}~(b), when the delay constraint is relaxed, the
scheme without SEP tends to select excessively large batches, which
accelerates energy depletion and causes premature training termination. These results demonstrate the importance of joint
ISCC resource design for reliable and energy-sustainable VFEEL.

\section{Conclusion}
In this paper, we studied dynamic view selection for
ISCC-enabled VFEEL under sensing, communication, latency,
and energy constraints. Based on a selection-aware convergence
bound, we developed a convergence-guided joint view selection
and resource-allocation scheme. Simulation results on wireless sensing tasks
verified that the proposed scheme outperforms benchmark methods
under different noisy-view levels and resource budgets.

\clearpage
\bibliographystyle{unsrt}
\bibliography{Ref}
\end{document}